\documentclass{article}
\usepackage[utf8]{inputenc}
\usepackage[utf8]{inputenc}
\usepackage{textcomp}
\usepackage{graphicx}
\usepackage{amsfonts}
\usepackage{booktabs}
\usepackage{multirow}
\usepackage{amsmath}
\usepackage{amsthm}
\usepackage{amssymb}
\usepackage[all]{xy}
\usepackage{fancyhdr}
\usepackage[active]{srcltx}
\usepackage{hyperref}
\usepackage[a4paper, total={6in, 8in}]{geometry}
\usepackage[T1]{fontenc}
\usepackage[utf8]{inputenc}
\usepackage{floatrow}
\usepackage{caption}

\usepackage{subcaption}
\usepackage{algorithm}
\usepackage{algpseudocode}
\usepackage{natbib}
\usepackage{authblk}
\usepackage{float} 
\usepackage{hyperref}
\usepackage{cleveref}
\usepackage{tikz,xcolor}
\usetikzlibrary{positioning,arrows.meta}
\usepackage{comment}
\usepackage{booktabs}
\usepackage{siunitx}

\newtheorem{definition}{Definition}
\newtheorem{theorem}{Theorem}

\newtheorem{lemma}{Lemma}[section]
\newtheorem{remark}{remark}[section]
\newtheorem{corollary}{corollary}[section]
\newenvironment{keywords}
  {\par\medskip\noindent\textbf{Keywords: }\ignorespaces}
  {\par\medskip}

\title{Likelihood-based estimation of logistic random dot product graphs under partial observation}

\author{%
Udbhav Dalavai\thanks{Corresponding author: \texttt{u.dalavai@bbk.ac.uk}}
\qquad
Swati Chandna\thanks{\texttt{s.chandna@bbk.ac.uk}}\\
{\small School of Computing and Mathematical Sciences}\\
{\small Birkbeck, University of London}
}

\date{December 2026}

\begin{document}

\maketitle

\begin{abstract}
Latent position estimation in random dot product graphs (RDPGs) is commonly performed using adjacency spectral embedding (ASE), which exploits the low-rank structure of the edge-probability matrix. However, this structure is generally lost under a logistic link, and partial network observation introduces additional challenges for estimation. We consider a logistic RDPG with an intercept controlling network sparsity and centered latent positions capturing network structure. We propose centered adjacency spectral embedding (cASE), a spectral estimator based on a first-order linearization of the logistic link, and derive a bias--variance decomposition for its oracle-scaled version under full observation. We show that cASE exhibits a non-vanishing asymptotic error under fixed signal strength, but is consistent under a shrinking-signal regime. Motivated by this limitation, we develop a likelihood-based refinement procedure initialized by cASE. We establish a local Polyak--{\L}ojasiewicz inequality for the population objective with the true intercept and characterize conditions under which cASE provides a suitable initialization. To accommodate partially observed networks, we introduce a masked Bernoulli likelihood that distinguishes unobserved edges from observed non-edges and establish a finite-sample error bound for the corresponding maximum-likelihood estimator under a restricted sampling condition. Simulation studies and applications to London transport and Facebook100 networks demonstrate improvements in link prediction and community recovery over spectral estimators, with competitive performance relative to existing methods for partially observed networks.
\end{abstract}


\section{Introduction}

Networks arise naturally in a wide range of applications, including social interactions, biological systems, transportation infrastructure, and information systems. Statistical analysis of such data requires models that capture the dependence structure of network connections while remaining computationally tractable; see \citet{goldenberg2010survey} and \citet{kolaczyk2017topics} for comprehensive overviews. Latent space models provide a flexible framework for representing network structure by associating each node $i\in\{1,\ldots,n\}$ with a low-dimensional latent position $x_i$. The probability of an edge between two nodes is then determined by a function of their latent positions \citep{Hoff2002}. Depending on the model, this function may depend on the distance between latent positions, their inner product, or other measures of similarity.

Early approaches to inference for latent space models were largely Bayesian, typically relying on Markov chain Monte Carlo methods for posterior computation \citep{hoff2003,hoff2007,handcock2007model,krivitsky2009}. Although these methods provide a principled framework for uncertainty quantification, their computational cost can limit their applicability to large networks. Subsequently, more scalable approaches to latent position estimation have been developed, particularly those based on spectral methods.

A prominent example is the random dot product graph (RDPG), in which edge probabilities are determined by inner products of latent positions \citep{young2007random}. The resulting probability matrix admits a low-rank positive-semidefinite factorization, making spectral methods particularly attractive for estimation. Adjacency spectral embedding (ASE), which estimates latent positions from the leading eigenvectors and eigenvalues of the adjacency matrix, is computationally efficient and enjoys well-established statistical guarantees \citep{athreya2018statistical,grdpg}. Its effectiveness relies on the low-rank structure of the probability matrix, connecting latent position estimation to classical low-rank matrix approximation \citep{eckart1936approximation}.

Despite these advantages, the standard RDPG imposes an identity-link relationship between latent inner products and edge probabilities. This restricts the admissible latent positions and may limit the range of network structures that can be represented. An alternative is the logistic RDPG, which incorporates the canonical logit link for Bernoulli-distributed edges \citep{aaai}. Specifically, we consider
\begin{align}
\Pr(A_{ij}=1\mid X,\rho)
=\sigma(\rho+x_i^\top x_j),
\qquad i<j,
\end{align}
where $\sigma(u)=(1+e^{-u})^{-1}$ is the inverse-logit function, $X=(x_1,\ldots,x_n)^\top$ is the matrix of latent positions, and $\rho\in\mathbb R$ is an intercept controlling the overall network sparsity. The introduction of the logistic link, however, creates a fundamental challenge for spectral estimation. Although the matrix of natural parameters has the low-rank representation
\begin{align}
\Theta=\rho\mathbf{1}\mathbf{1}^\top+XX^\top,
\end{align}
the corresponding probability matrix $P=\sigma(\Theta)$ is generally not low rank, where the logistic function is applied entrywise. Consequently, direct spectral embedding of the adjacency matrix no longer exploits an exact low-rank factorization of the edge probabilities.

To address this difficulty, we introduce centered adjacency spectral embedding (cASE), motivated by a first-order Taylor expansion of the logistic function around the intercept. This approximation separates the constant connectivity component from the contribution of the latent inner products, yielding a computationally tractable spectral estimator. However, the higher-order terms introduce a systematic approximation bias. Our analysis shows that, for the oracle-scaled estimator under full observation, this bias can persist asymptotically under fixed latent signal strength, whereas consistency can be obtained under an appropriate shrinking-signal regime. These results identify an important limitation of spectral linearization and motivate using cASE as an initialization for likelihood-based refinement rather than relying on it as a standalone estimator.

Likelihood-based methods provide a natural means of addressing this limitation by directly incorporating the Bernoulli observation model. Recent work has investigated likelihood refinement of spectral embeddings and related estimation procedures for RDPGs and latent space models \citep{xie2023efficient,wu2025statistical,li2023statistical}. Particularly relevant are \citet{universal_latent}, who study logistic latent-space models using spectral initialization, and \citet{aaai}, who develop a spectral approximation to maximum-likelihood estimation for logistic RDPGs based on normalized adjacency matrices and a regression-based scaling procedure. Our approach differs by using double centering to remove the constant component and a closed-form scaling motivated by linearization, followed by likelihood refinement. We further investigate the conditions under which this initialization is suitable for subsequent optimization.

An additional challenge arises when the network is only partially observed. In many applications, the absence of a recorded interaction does not necessarily indicate the absence of an edge. For example, network data may be incomplete because of limited sampling, measurement constraints, or restricted access to information. Treating unobserved node pairs as non-edges can distort the estimated network structure and compromise subsequent inference. This distinction is particularly important for link prediction, where the objective is to infer unobserved connections from the available network information \citep{liben2003link,lu2011link,chatterjee2015matrix,levina,gaucher2021}. Here, we focus on the static setting of recovering missing network connections, rather than predicting links that may form in the future.

To distinguish missing observations from observed non-edges, let $M_{ij}\in\{0,1\}$ indicate whether the edge status of node pair $(i,j)$ is observed. We assume that the observation mask is known and construct a masked Bernoulli likelihood using only those pairs for which $M_{ij}=1$. In this formulation, the intercept governs the underlying edge probabilities, whereas the observation mask determines which dyads contribute to estimation. This separates the roles of network sparsity and observation sparsity and provides a likelihood-based framework for latent position estimation under partial observation.

In this paper, we develop and analyze a spectral initialization and likelihood-refinement framework for logistic RDPGs, with particular emphasis on the effects of nonlinear edge probabilities and incomplete network observation. Our main contributions are summarized below.
\begin{itemize}
\item \textbf{Centered spectral estimation and its limitations.}
We propose centered adjacency spectral embedding (cASE), based on a first-order linearization of the logistic link. For the oracle-scaled estimator under full observation, we derive a bias--variance decomposition of its mean squared error, comprising squared bias, linear variance, a covariance term, and remainder variance. We characterize its asymptotic behavior, establishing a non-vanishing error under fixed signal strength and consistency under an appropriate shrinking-signal regime.

\item \textbf{Initialization and local likelihood geometry.}
Motivated by the limitations of cASE, we investigate its suitability as an initialization for likelihood-based refinement. We establish conditions under which the population logistic objective, with the true intercept, satisfies a local Polyak--{\L}ojasiewicz (PL) inequality, and characterize when cASE lies within the corresponding neighborhood. In particular, our analysis identifies favorable conditions under shrinking signal strength or weak community structure in block-structured networks.

\item \textbf{Likelihood estimation under partial observation.}
We formulate a masked Bernoulli likelihood that distinguishes observed non-edges from unobserved node pairs and develop an alternating projected-gradient algorithm for estimating the model parameters. Under a restricted sampling condition, we establish a finite-sample error bound for the masked maximum-likelihood estimator.

\item \textbf{Numerical and empirical evaluation.}
We evaluate the proposed methods through simulations and applications to partially observed networks, including the London transport network and covariate-induced observation mechanisms on Facebook100 networks. The results demonstrate improvements in link prediction and community recovery over spectral estimators and competitive performance relative to existing approaches.
\end{itemize}

The theoretical analyses address complementary aspects of the estimation problem: the bias-variance decomposition concerns oracle-scaled cASE under full observation, the local PL analysis concerns the population objective with the true intercept, and the finite-sample estimation bound applies to the masked likelihood under the stated sampling conditions.

The remainder of the paper is organized as follows. Section \ref{sec:related} discusses the connections between our proposed methods and related work in the literature; Section~\ref{sec:model} introduces the logistic RDPG under partial observation and develops cASE, the masked likelihood, and the likelihood-refinement algorithm. Section~\ref{sec:theory} establishes the theoretical properties of the proposed estimators and the local geometry of the population objective. Section~\ref{sec:experiments} presents simulation results and applications to London transport and Facebook100 networks. Proofs and additional implementation details are provided in the appendices.

\section{Related Work}\label{sec:related}
\paragraph{Latent position estimation and likelihood refinement.}
Latent space models have been extensively studied as flexible representations of network dependence \citep{Hoff2002,hoff2003,hoff2007,handcock2007model,krivitsky2009}. For RDPGs, spectral methods provide computationally efficient estimators of latent positions with established asymptotic properties \citep{athreya2018statistical,grdpg}. More recent research has investigated likelihood-based alternatives and refinements of spectral estimators. In particular, \citet{xie2023efficient} proposed a one-step likelihood refinement of ASE, while \citet{wu2025statistical} developed a tractable surrogate-likelihood approach. Statistical guarantees for maximum-likelihood estimation under general latent space models have also been studied by \citet{li2023statistical}.

Closely related to our work, \citet{aaai} considered maximum-likelihood estimation in logistic RDPGs using a spectral procedure involving normalized adjacency matrices and regression-based scaling. Other relevant developments include spectral initialization for logistic latent space models \citep{universal_latent} and likelihood-based estimation for dynamic logistic inner-product models \citep{zhao2024structured}. Recent work has further investigated connections between spectral initialization and likelihood refinement \citep{tian2026bridging,tian2026efficient, huang2026good}. Our approach contributes to this literature by analyzing the approximation bias of centered spectral embedding and investigating conditions under which it provides a suitable initialization for likelihood refinement.

\paragraph{Connections to nonlinear matrix recovery.}
The logistic RDPG can be viewed as a structured latent-variable generalized linear model. For each node pair, the Bernoulli natural parameter is
\[
\Theta_{ij}=\rho+x_i^\top x_j.
\]
Thus, the natural-parameter matrix consists of a constant component and a low-rank positive-semidefinite component. This connects logistic RDPGs to exponential-family PCA and logistic PCA, which impose low-dimensional structure on the natural parameters of non-Gaussian observations \citep{collins2001generalization,landgraf2020dimensionality}.

Estimation of the latent positions can also be formulated as a nonconvex low-rank optimization problem. The geometry and convergence properties of such problems have been investigated extensively, including conditions under which suitable initialization and local regularity enable reliable optimization using first-order methods \citep{sun2016guaranteed,bhojanapalli2016global,ge2017no,zhang2018much,bi2022local}. These developments motivate our analysis of the local geometry of the population logistic objective and the suitability of cASE for initialization. Our results distinguish the approximation properties of the spectral estimator, the local geometry of the likelihood, and the statistical accuracy of estimation under partial observation.

\paragraph{Partial observation and matrix completion.}
Estimation from incomplete network observations is closely related to link prediction and matrix completion. Classical matrix-completion methods establish conditions for recovering low-rank matrices from partially observed entries \citep{cai2010singular,candes2010matrix,candes2012exact,mazumder2010spectral}. Of particular relevance is one-bit matrix completion, which models binary observations through nonlinear link functions while imposing low-rank structure on the underlying parameter matrix \citep{1bit}.

Our setting shares this nonlinear observation structure but additionally exploits the symmetric positive-semidefinite factorization induced by latent node positions. Rather than focusing solely on matrix recovery, we seek latent representations that can also be used for downstream network tasks, including community detection and link prediction. Related approaches to inference from partially observed networks include nonparametric methods incorporating nodal covariates \citep{levina} and methods developed for stochastic block models \citep{gaucher2021}. Our masked-likelihood formulation explicitly distinguishes observed non-edges from unobserved dyads, while retaining the latent position structure of the logistic RDPG.

\paragraph{Connections to other network models.}
The logistic RDPG is also related to graphon models and stochastic block models. Graphon-based approaches provide flexible nonparametric representations of network structure \citep{bickel2009nonparametric,wolfe2013nonparametric,klopp2017oracle,chandna2022local}. In contrast, our framework imposes a fixed-dimensional latent inner-product structure and focuses on estimation of the corresponding node embeddings.

When nodes belonging to the same community share a common latent position, the logistic RDPG induces a stochastic block model \citep{holland1983stochastic}. This connection motivates the use of latent position estimates for community recovery and relates our work to spectral clustering methods for block-structured networks \citep{rohe2011spectral,sussman2012consistent,lei2015consistency,lyzinski2014perfect}. The representational properties of logistic RDPGs relative to standard RDPGs have also been investigated in \citet{aaai}.

Finally, covariate-adjusted extensions of RDPGs and generalized RDPGs allow observed node or edge characteristics to contribute to network formation \citep{mele2023spectral,mu2022spectral,chandna2025profile}. Although we do not include covariates in the estimation model, we use node covariates in our empirical analysis to construct structured observation mechanisms and assess the performance of the proposed approach under partial observation.

\subsection{Notation}
For $n\in\mathbb{N}$, let $[n]:=\{1,\dots,n\}$; $i,j\in[n]$ index nodes, $d$ is the latent dimension, and $k$ the number of communities. $\mathbf{1}$ is the all-ones vector, $I_n$ the identity, and $H:=I_n-\frac1n\mathbf{1}\mathbf{1}^\top$ the centering matrix. $A,\tilde A\in\{0,1\}^{n\times n}$ denote the true and observed adjacency matrices, and $M^{(\alpha)},M^{(\beta)}$ (or $M$, once $\beta\equiv1$) the observation masks with sampling rates $\alpha,\beta$.

Latent positions are $X=[x_1,\dots,x_n]^\top\in\mathbb{R}^{n\times d}$ ($*$ denotes true), with Gram matrix $T:=XX^\top$, sparsity parameter $\rho$, logit matrix $\Theta:=\rho\mathbf{1}\mathbf{1}^\top+T$, and probability matrix $P:=\sigma(\Theta)$, where $\sigma(u)=1/(1+e^{-u})$ is the logistic sigmoid with derivatives $\sigma',\sigma''$. The empirical masked negative log-likelihood is $\ell(X,\rho)$.

$\hat U_d,\hat\Lambda_d$ are the leading eigenvectors and eigenvalues of $HAH$, and $U^*,\Lambda$ those of $T^*$, with $P_0:=U^*U^{*\top}$; $\lambda_d(\cdot)$ is the $d$-th largest eigenvalue, and $[S]_{d,+}$ the rank-$d$ positive part of a symmetric $S$. The constraint set is $\mathcal C_B:=\{X:\ X^\top\mathbf{1}=0,\ \max_i\|x_i\|_2^2\le B\}$.

$\|\cdot\|_F,\|\cdot\|_{\mathrm{op}},\|\cdot\|_\infty,\|\cdot\|_*$ denote the Frobenius, operator, entrywise-max, and nuclear norms, $\sigma_{\min}(\cdot)$ the smallest singular value, $X\circ Y$ the Hadamard product with $X^{\circ r}$ the entrywise power, and $a_n\lesssim b_n$ means $a_n=O(b_n)$.

\section{The logistic RDPG model}\label{sec:model}

We begin by recalling the definition of the Random dot product graph (RDPG), \citep{young2007random, athreya2018statistical}.
\begin{definition}[Random dot product graph]
Let $A\in\{0,1\}^{n\times n}$ be a symmetric adjacency matrix with $A_{ii}=0$ and latent positions $X\in\mathbb R^{n\times d}$ with rows $x_i$ and $d$ latent dimension. Under a random dot product graph 
the entries $A_{ij}$, $i<j$, are independent Bernoulli variables with
\begin{align}
P_{ij}=\Pr(A_{ij}=1\mid X)=x_i^\top x_j.
\end{align}
\end{definition}

The logistic random dot product graph (logistic RDPG) extends the RDPG model by introducing the canonical link function for Bernoulli-distributed edges, \citet{aaai}. We additionally incorporate a parameter to control network sparsity, as defined below. 

\begin{definition}[Logistic RDPG]
A logistic RDPG is a random dot product graph with the canonical logit link function
\[
g(p)=\log\left(\frac{p}{1-p}\right).
\]
Thus, the edge probabilities satisfy
\begin{align}
g(P_{ij})=\rho+x_i^\top x_j,
\end{align}
or equivalently,
\begin{align}
P_{ij}=\sigma(\rho+x_i^\top x_j),
\end{align}
where $\sigma(u)=(1+e^{-u})^{-1}$ is the inverse logit function and $\rho\in\mathbb R$ is an intercept parameter controlling the overall network sparsity.
\end{definition}

We impose a centering constraint on the latent positions to distinguish the connectivity baseline from the latent structure. This distinction is particularly natural in block-structured networks, where a dominant connectivity component may coexist with additional directions encoding community structure \citep{nadakuditi2012graph}.
The following two remarks illustrate the two roles of the logistic RDPG parametrization: the intercept controls the baseline connectivity, and the latent inner products encode community structure.

\begin{remark}[Relation to sparse graphon models]\label[remark]{rem:rem1}
Classical sparse graphon models introduce sparsity multiplicatively, $A_{ij}\mid f\sim\mathrm{Bernoulli}(\rho_nf_{ij})$, with $f$ normalized so that $\rho_n$ is the global edge density, estimated by the empirical density $\hat\rho_n=\binom n2^{-1}\sum_{i<j}A_{ij}$ \citep{olhede2014network}. Our formulation is the logit-scale analogue, $f_{ij}=\sigma(x_i^\top x_j+\rho)$. Under the centering assumption $\mathbb E[x_i^\top x_j]\equiv0$, which fixes the ambiguity $(x_i^\top x_j,\rho)\mapsto(x_i^\top x_j-c,\rho+c)$, a first-order Taylor expansion gives $\bar p:=\binom n2^{-1}\sum_{i<j}\mathbb E[A_{ij}]\approx\sigma(\rho)$, so $\rho$ plays the role of $\rho_n$ on the logit scale. 
\end{remark}

\begin{remark}[Homogeneous SBMs]
This parametrization is particularly natural for homogeneous SBMs. The block matrix $B=\begin{bmatrix}p&q\\q&p\end{bmatrix}$ can be written as $\tfrac{p+q}2\mathbf 1\mathbf 1^\top+\tfrac{p-q}2xx^\top$ \citep{nadakuditi2012graph}, where $x$ is the community eigenvector and the constant direction is modelled by $\rho$. Moreover, $\mathrm{logit}(p)-\mathrm{logit}(q)=\frac{p-q}{\xi(1-\xi)}\ge4(p-q)$ for some $\xi\in(q,p)$, so differences between block probabilities are larger on the logit scale and can produce better-separated clusters for logistic-RDPG over linear RDPG.
\end{remark}

\subsection{Likelihood estimation under partial observation}
Let $A_{ij}$ be the true adjacency matrix and $\tilde A_{ij}$ the observed one. Following \citet{levina}, with $\alpha_{ij}:=\Pr(\tilde A_{ij}=1\mid A_{ij}=1)$ and $\beta_{ij}:=\Pr(\tilde A_{ij}=0\mid A_{ij}=0)$, introduce independent masks $M^{(\alpha)}_{ij}\sim\mathrm{Bernoulli}(\alpha_{ij})$ and $M^{(\beta)}_{ij}\sim\mathrm{Bernoulli}(1-\beta_{ij})$, so that
\begin{align}
\tilde A_{ij}=M^{(\alpha)}_{ij}A_{ij}+(1-A_{ij})M^{(\beta)}_{ij}.
\end{align}
We study $\beta\equiv1$, in which case $\tilde A=M\circ A$ with $M=M^{(\alpha)}$ known: an observed edge is always a true edge, while an unobserved edge may be either a non-edge or an unobserved edge. The masked negative log-likelihood is
\begin{align}
\ell(X,\rho)=-\sum_{i<j}M_{ij}\Big[\tilde A_{ij}\Theta_{ij}-\log\big(1+e^{\Theta_{ij}}\big)\Big],\qquad \Theta=\rho\mathbf 1\mathbf 1^\top+XX^\top, \label{eq:masked-ll}
\end{align}
with gradient $\nabla_X\ell(X,\rho)=\{M\circ(P-\tilde A)\}X$, where $M$ has zero diagonal. Only entries with $M_{ij}=1$ contribute, so unobserved pairs are not treated as non-edges.

For any symmetric perturbation $K$, $\ell$ has Hessian
\begin{align}
\langle\nabla^2\ell(\Theta)K,K\rangle=\sum_{i<j}M_{ij}\,\sigma'(\Theta_{ij})\,K_{ij}^2,\qquad \sigma'(t)=\sigma(t)\{1-\sigma(t)\},
\end{align}
which degenerates whenever $\alpha\to0$ or $\Theta_{ij}\to-\infty$. Moreover, $\rho$ and the mask $M$ address two different sources of sparsity, and conflating them produces biased estimates. If $M$ is ignored and the true latent positions are fixed, the fitted intercept satisfies $\hat p_{ij}\approx\mathbb E[\tilde A_{ij}\mid x_i^*,x_j^*]=\alpha p^*_{ij}$, so $\sigma(x_i^{*\top}x_j^*+\hat\rho)\approx\alpha\,\sigma(x_i^{*\top}x_j^*+\rho^*)$. In the sparse limit $\sigma(u)\approx e^u$ this gives $e^{\hat\rho}\approx\alpha e^{\rho^*}$, i.e.
\begin{align}
\hat\rho\approx\rho^*+\log\alpha<\rho^*. \label{eq:rho-confound}
\end{align}
As $\alpha\to0$ the fitted intercept diverges to $-\infty$ purely as an artifact of unmodeled missingness: the model explains missing edges by inflating apparent sparsity, confounding graph sparsity with observation sparsity. This is precisely what the mask in \eqref{eq:masked-ll} prevents.

\subsection{Methodology}\label{sec:method}
We minimize the masked negative log-likelihood in \eqref{eq:masked-ll} using Algorithm~\ref{alg:apgd}. Each iteration takes a projected gradient step in $X$ with Armijo backtracking to enforce the centering and row-norm constraints, then updates $\rho$ by solving a one-dimensional convex minimization problem.

We initialize $X^{(0)}$ using the centred adjacency spectral embedding described in \cref{sec:case}. Motivated by \cref{rem:rem1}, we set the initial intercept to the logit of the observed edge density,
\[
\rho^{(0)}=\operatorname{logit}(\hat{\bar p}),
\qquad
\hat{\bar p}=\frac{\sum_{i<j}M_{ij}\tilde A_{ij}}{\sum_{i<j}M_{ij}}.
\]

\begin{algorithm}
\caption{Alternating projected gradient descent for logistic RDPG}
\label{alg:apgd}
\begin{algorithmic}[1]
\Require $\tilde A\in\{0,1\}^{n\times n}$, symmetric mask $M\in\{0,1\}^{n\times n}$, dimension $d$, bound $B$, initial step $s_0$, backtracking parameters $\gamma,\kappa\in(0,1)$, maximum iterations $N$, $X^{(0)}$, and $\rho^{(0)}$
\State Define $\mathcal C_B\gets\{X\in\mathbb R^{n\times d}:X^\top\mathbf1=0,\ \max_i\|x_i\|_2^2\le B\}$
\For{$t=0,1,\dots,N-1$}
  \State $P^{(t)}\gets\sigma\big(X^{(t)}X^{(t)\top}+\rho^{(t)}\mathbf1\mathbf1^\top\big)$
  \State $\nabla_X\gets\big[M\circ(P^{(t)}-\tilde A)\big]X^{(t)}$
  \State $s\gets s_0$,\quad $\ell_0\gets\ell(X^{(t)},\rho^{(t)})$,\quad $\mathrm{accepted}\gets\mathrm{false}$
  \Repeat
    \State $Y\gets\Pi_{\mathcal C_B}\big(X^{(t)}-s\nabla_X\big)$
    \If{$\ell(Y,\rho^{(t)})\le\ell_0+\kappa\langle\nabla_X,\,Y-X^{(t)}\rangle$}
      \State $\mathrm{accepted}\gets\mathrm{true}$
    \Else
      \State $s\gets\gamma s$
    \EndIf
  \Until{$\mathrm{accepted}$}
  \State $X^{(t+1)}\gets Y$
  \State $\rho^{(t+1)}\gets\operatorname*{arg\,min}_{\rho}\ell(X^{(t+1)},\rho)$
\EndFor
\State \Return $(\widehat X,\widehat\rho)\gets(X^{(N)},\rho^{(N)})$
\end{algorithmic}
\end{algorithm}

\subsection{Centred Adjacency Spectral Embedding (cASE)}
\label{sec:case}
The likelihood-based estimation introduced in the previous section involves a non-convex optimization problem in the latent position $X$ making the choice of initialization particularly important. We therefore seek a computationally efficient spectral estimator that exploits the underlying low-rank structure of the logistic-RDPG model. In this section, we develop such an estimator study its statistical properties, showing that it is generally inconsistent under a fixed latent signal due to the nonlinearity of the link function. Nevertheless, under suitable conditions, it provides a sufficiently accurate initializer for subsequent likelihood refinement. 

Unlike the classic linear RDPG, the low-rank structure of the logistic RDPG is embedded within the nonlinear link function and hence a direct spectral decomposition of $P^*$ does not necessarily recover the underlying latent structure. To obtain a spectral approximation, we begin with a first order Taylor expansion around $\rho^*$. Let $p^*:=\sigma(\rho^*)$ and define the linearization remainder by $R_{ij}:=\sigma(\rho^*+T^*_{ij})-p^*-\sigma'(\rho^*)\,T^*_{ij}$. Then, for $i\neq j$,
\begin{equation}\label{eq:taylor}
  \mathbb{E}[A_{ij}]=\sigma(\rho^*+T^*_{ij})=p^*+\sigma'(\rho^*)\,T^*_{ij}+R_{ij},
\end{equation}
so $\mathbb{E}[A]\approx p^*\mathbf 1\mathbf 1^\top+\sigma'(\rho^*)\,T^*$. Since $T^*$ is centered and $H\mathbf 1=0$, double centering removes the constant term:
\begin{equation}\label{eq:Epop}
  H\,\mathbb{E}[A]\,H\;\approx\;\sigma'(\rho^*)\,T^*.
\end{equation}

This motivates the \emph{centred Adjacency Spectral Embedding} (cASE). Let $\hat S = \hat U_d \hat\Lambda_d \hat U_d^\top + \cdots$ be the leading rank-$d$ eigen decomposition of $HAH$, and let $\hat\sigma' = \hat p(1-\hat p) \approx \sigma'(\rho^*)$, where $\hat p$ is the observed edge density. We define
\begin{equation}\label{eq:case}
  \hat T^{(0)} \;:=\; \frac{1}{\hat\sigma'}\,\hat U_d\hat\Lambda_d\hat U_d^\top,
  \qquad
  \hat X^{(0)} \;:=\; \hat U_d
    \!\left(\frac{\hat\Lambda_d}{\hat\sigma'}\right)^{\!1/2}.
\end{equation}

The centred ASE is not a consistent estimator of $T^*$: it incurs a non-vanishing second-order linearization bias that persists as $n\to\infty$. In the further sections, we study conditions under which the resulting $\hat T^{(0)} = \hat X^{(0)}\hat X^{(0)\top}$ serves as an initializer for obtaining ML solution; specifically, $\hat T^{(0)}$ lies within the Polyak--\L{}ojasiewicz ball around $T^*$, from which the population gradient-descent algorithm converges linearly to the ML solution.

\begin{remark}[Double centering]
  Although $T^*=X^*X^{*\top}$ is centered, the nonlinear link can still induce heterogeneous expected degrees. Let $R_{ij}=\sigma(\rho^*+T^*_{ij})-\sigma(\rho^*)-\sigma'(\rho^*)T^*_{ij}$ be the exact remainder, so that
  \begin{align*}
    P^* &= \sigma(\rho^*)\mathbf 1\mathbf 1^\top + \sigma'(\rho^*)T^* + R .
  \end{align*}
  Since $\sum_j T^*_{ij}=0$ and ignoring diagonal, the expected degree of node $i$ is $n\sigma(\rho^*)+nr_i$ with $r_i=n^{-1}\sum_j R_{ij}$, so degree  heterogeneity comes from the nonlinear remainder $R$. Using $H\mathbf 1=\mathbf 0$ and $HX^*=X^*$,
  \begin{align*}
    HP^*H &= \sigma'(\rho^*)\,T^* + HRH
  \end{align*}
  Double centering thus preserves the first-order latent signal while projecting out these components. Recent work on random geometric graphs discusses this precisely, where double centering is used to remove latent-induced degree variations \citep{mao2026recovery,fernandez2026spectral}.
\end{remark}

\begin{remark}
Let $u_1,\lambda_1$ be the leading eigenpair of $A$ and $\zeta:=|u_1^\top\mathbf 1|/\sqrt n$. Then
\begin{equation*}
  \big\|H(\lambda_1 u_1u_1^\top)H\big\|_{\mathrm{op}} = \lambda_1(1-\zeta^2),
\end{equation*}
so a fraction $1-\zeta^2$ of the leading eigenvalue retains centering. When $\zeta\approx1$ this residual is negligible. This is precisely the structural advantage $\hat T^{(0)}$ has for block-structured networks: if the leading eigenpair of $A$ represents an approximately uniform ``everyone is connected'' baseline, with the remaining rank-$(K-1)$ structure carrying the community signal, and double-centering recovers this decomposition whenever $\zeta \approx 1$. In particular, under a low-signal regime classic dimension selection methods \citet{zhu2006automatic} under selects the dimensions as recently discussed in \cite{hong2026network}, our cASE can be viewed as a special case of their degree corrected version.
\end{remark}

\begin{theorem}[Bias-variance decomposition of cASE]
\label{thm:case-bias-variance}
Let $A \sim \mathrm{Bernoulli}(P^*)$ with $P^* = \sigma(\rho^* + T^*)$, $T^* = X^*X^{*\top}$ of rank $d$ and centered latent positions ($HX^*=X^*$). Let $\hat T_0 = \sigma'(\rho^*)^{-1}[HAH]_{d,+}$ be the centered ASE estimator, and let $\mathcal L(M) = HMP_0 + P_0MH - P_0MP_0$ for the tangent-space projection onto the rank-$d$ eigenspace $P_0 = U^*U^{*\top}$ of $T^*$. Then
\begin{align}
\frac{\mathbb E\|\hat T_0-T^*\|_F^2}{n^2} ={}& \frac{1}{n^2}\left\|B_2 + C + \frac{\mathbb E[\tilde Q]}{\sigma'(\rho^*)}\right\|_F^2 \nonumber \\
&+ \frac{1}{n^2\sigma'(\rho^*)^2}\sum_{k<l}P^*_{kl}(1-P^*_{kl})\,\|\mathcal L(F^{kl})\|_F^2 \nonumber \\
&+ \frac{2}{n^2\sigma'(\rho^*)^2}\,\mathbb E\big\langle \mathcal L(\mathcal E),\,\tilde Q\big\rangle_F \nonumber \\
&+ \frac{\mathbb E\|\tilde Q\|_F^2 - \|\mathbb E\tilde Q\|_F^2}{n^2\sigma'(\rho^*)^2}, \label{eq:case-mse-exact}
\end{align}
where
\begin{align*}
B_2 &= \frac{\sigma''(\rho^*)}{2\sigma'(\rho^*)}\,\mathcal L\!\big((T^*)^{\circ 2}\big), \qquad
C = \frac{1}{\sigma'(\rho^*)}\,\mathcal L(R_3 - D),
\end{align*}
$F^{kl} = e_ke_l^\top + e_le_k^\top$, $D = \mathrm{diag}(P^*)$, $\mathcal E = A - (P^*-D)$, $R_3$ is the third-order Taylor remainder of $\sigma$ at $\rho^*$, and $\tilde Q$ is the rank-$\le 3d$ spectral truncation remainder satisfying $[\hat S]_{d,+} = \sigma'(\rho^*)T^* + \mathcal L(Z) + \tilde Q$ with $Z = H(R-D)H + H\mathcal E H$.
\end{theorem}

\begin{proof}
    Appendix \ref{app:bias-var}
\end{proof}

\begin{corollary}[Fixed signal]
\label{cor:case-fixed-floor}
Let $n$ be even and consider the balanced two-block design $s_i \in \{-1,1\}^n$ with equal block sizes and $\mathbf 1^\top s = 0$, latent positions $x_i^* = \sqrt{t}\,s_i$ so that $T^* = t\,ss^\top$, with $\rho^*$ and $t > 0$ fixed as $n\to\infty$. Define $p = \sigma(\rho^*+t)$, $q = \sigma(\rho^*-t)$, and
\[
c_t = \frac{p-q}{2\sigma'(\rho^*)}.
\]
Then
\[
\frac{1}{n^2}\,\mathbb E\|\hat T_0 - T^*\|_F^2 \;\longrightarrow\; (c_t - t)^2 \;\ge\; 0.
\]
In particular, cASE is inconsistent under a fixed latent signal: its per-entry MSE converges to a nonnegative value determined entirely by $(\rho^*,t)$.
\end{corollary}

\begin{proof}
Appendix \ref{app:fixed}.
\end{proof}

\begin{corollary}[Shrinking signal]
\label{cor:case-shrinking}
Suppose $d$ and $\rho^*$ are fixed and $\tau_n = \max_{i,j}|T^*_{ij}| \to 0$ as $n \to \infty$, with, for some fixed $c>0$,
\[
\lambda_d(T^*) \ge c\,n\tau_n, \qquad \frac{\log n}{\sqrt n\,\tau_n} \to 0, \qquad \sqrt n\,\tau_n^3 \to 0.
\]
Then
\[
\frac{1}{n^2}\,\mathbb E\|\hat T_0-T^*\|_F^2 \;=\; \frac{\|B_2\|_F^2}{n^2} + \frac{2d}{n\,\sigma'(\rho^*)} + o\!\left(\frac{\|B_2\|_F^2}{n^2} + \frac{1}{n}\right).
\]
In particular, $\hat T_0$ is consistent $n^{-2}\mathbb E\|\hat T_0-T^*\|_F^2 \to 0$.
\end{corollary}

\begin{proof}
Appendix \ref{app:shrinking}.
\end{proof}

To demonstrate the above corollaries with numerical examples, we simulate networks parametrized as logistic RDPG with fixed $\rho^*=-1$  and $d=2$ under two signal regimes: fixed and shrinking signal. In both, a five block SBM is generated with increasing $n$, and we compare the oracle-scaled cASE against MLE initialized with it. In the shrinking regime we keep the block geometry fixed and rescale the latent positions so that $\tau_n=\max_{i,j}|T^*_{ij}|=(\log n/n)^{1/4}$, which satisfies the conditions of Corollary~\ref{cor:case-shrinking}: $\lambda_d(T^*)\asymp n\tau_n$ and $\log n/(\sqrt n\,\tau_n)=\sqrt n\,\tau_n^3=(\log n)^{3/4}/n^{1/4}\to 0$.

\begin{figure}[!t]
  \centering
  \begin{subfigure}[b]{0.48\textwidth}
    \includegraphics[width=\linewidth]{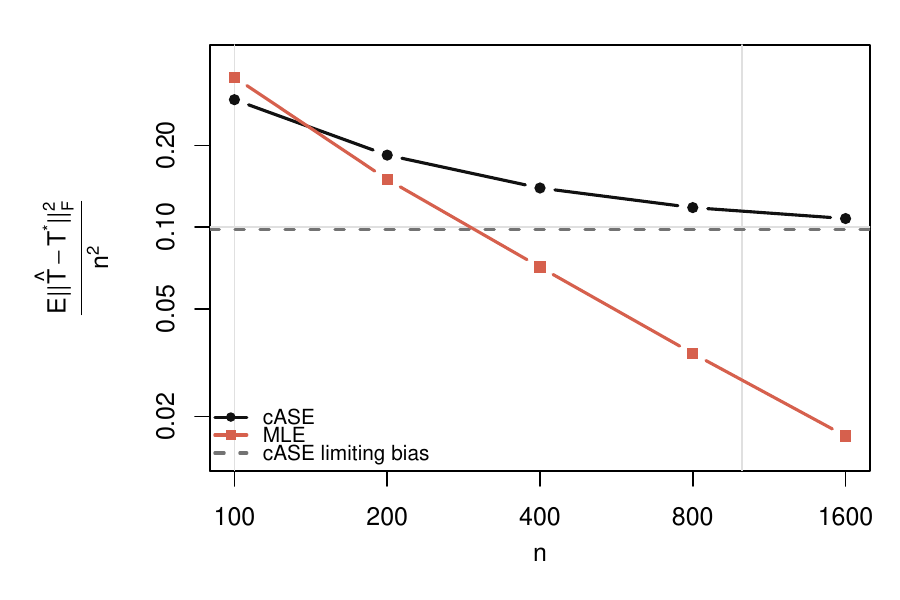}
    \caption{Fixed signal}
    \label{fig:cor1-floor}
  \end{subfigure}
  \hfill
  \begin{subfigure}[b]{0.48\textwidth}
    \includegraphics[width=\linewidth]{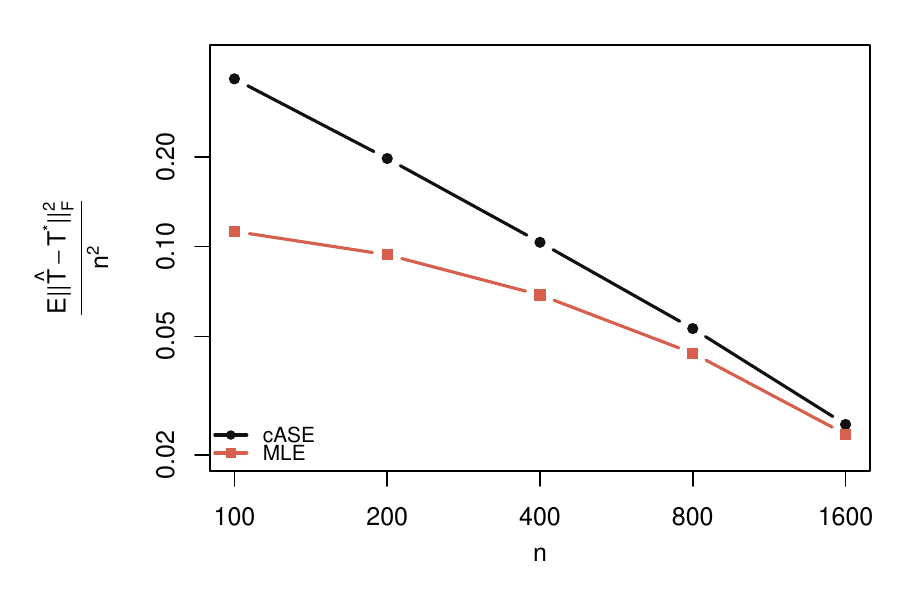}
    \caption{Shrinking signal}
    \label{fig:cor2-shrinking}
  \end{subfigure}
  \caption{Simulated per-entry MSE of cASE (black) and an oracle-$\rho$ MLE (red) against $n$, under the latent-position regimes of Corollaries~\ref{cor:case-fixed-floor} and~\ref{cor:case-shrinking}. Networks are drawn from a five-block logistic RDPG; both panels average over the same 20 Monte Carlo replicates per $n$.}
  \label{fig:case-floor-sim}
\end{figure}

Under a fixed signal (\ref{fig:cor1-floor}), cASE's entrywise MSE converges to a fixed value predicted in closed form, while MLE improves over this. Next, under shrinking signal strength (\ref{fig:cor2-shrinking}) ($\tau_n \rightarrow 0$) both estimators MSE vanishes, and the gap between them closes to zero.

\section{Theoretical results}\label{sec:theory}

The theoretical analysis involves four distinct sources of difficulty. The first is \emph{nonconvexity}: although the negative log-likelihood $\ell$ is convex in the logit matrix $\Theta$, the factorized parametrization $T=XX^\top$ is nonconvex in $X$. The second is \emph{adjacency sampling noise}: the observed graph is a single random realization with $A_{ij}\sim\operatorname{Bernoulli}(P^*_{ij})$. The third is \emph{linearization bias}: the spectral initializer is derived from a first-order expansion of the logistic link, so it estimates $T^*$ only up to a bias (Section~\ref{sec:case}). The fourth is \emph{partial observation}: we observe $\tilde A=M\circ A$, where $M_{ij}\sim\operatorname{Bernoulli}(\alpha_{ij})$ and the mask $M$ is known.

Our theoretical results are deliberately separated according to these sources of difficulty. We first study the oracle population function of fully observed logistic RDPG with $\rho=\rho^*$ fixed. On a bounded-logit domain, its Hessian admits uniform lower and upper bounds. These bounds are then used to establish a local Polyak--\L{}ojasiewicz inequality for the factorized population objective, with radius depending on the smallest nonzero eigenvalue of $T^*$ and the minimum logistic curvature. This result characterizes the deterministic local geometry of the population objective and does not account for adjacency sampling noise, linearization bias, or randomness in the observation mask.

We next connect the bias--variance analysis of centered adjacency spectral embedding (Theorem~\ref{thm:case-bias-variance}) to this geometry. Whether the cASE initializer lies inside the PL region is governed by the comparison between its mean squared error and the PL radius. Under a fixed latent signal, cASE has a non-vanishing bias floor (Corollary~\ref{cor:case-fixed-floor}), so entry into the PL region depends on problem constants and is not guaranteed. Under a shrinking latent signal, the bias vanishes (Corollary~\ref{cor:case-shrinking}) while the PL radius grows under certain signal strength, so cASE enters the PL region eventually and reliably, and the subsequent likelihood refinement converges linearly to the global solution. Finally, for the partially observed estimator, we derive a finite-sample bound for the estimated probability matrix under a restricted sampling condition on the observation mask. The resulting bound is therefore conditional on the stated mask regularity assumption.

Separately, Algorithm~\ref{alg:apgd} is a descent method from \emph{any} feasible initialization: the objective decreases monotonically, the best iterate has gradient-mapping norm $O(N^{-1/2})$, and every accumulation point is a stationary point of the masked likelihood.

\subsection{Population geometry and the local PL radius}
\label{sec:pl}

Throughout this subsection the intercept $\rho^*\in\mathbb R$ is fixed, and $B>0$ is a constant bounding both the latent row norms and the logits. For fixed $\rho^*$, define the fully observed population negative log-likelihood and its factored form by

\begin{align}
f(T):=\sum_{i<j}\Big[\log\big(1+e^{T_{ij}+\rho^*}\big)-P^*_{ij}\,(T_{ij}+\rho^*)\Big],\qquad g(X):=f(XX^\top). \label{eq:population}
\end{align}
Since $P^*_{ij}=\sigma(T^*_{ij}+\rho^*)$, we have $\nabla f(T^*)=0$, so $T^*$ minimizes $f$ and $g^*:=f(T^*)=\min_Xg(X)$. For any symmetric $K$,
\begin{align}
[\nabla^2f(T)](K,K)=\sum_{i<j}\sigma'(T_{ij}+\rho^*)\,K_{ij}^2. \label{eq:hessian-f}
\end{align}

Let $\mathcal D_B:=\{T:\ |T_{ij}|\le B\ \text{for all } i\ne j\}$,  $\epsilon_B:=\min_{|u|\le B+|\rho^*|}\sigma'(u)=\sigma'(B+|\rho^*|)>0$ and $\mathcal N_B:=\{X\in\mathcal C_B:\ XX^\top\in\mathcal D_B\}$. For the local convergence analysis, we use the Polyak--\L{}ojasiewicz inequality \citep{karimi2016linear} for the factored population objective $g$ defined in \eqref{eq:population}. Specifically, we establish that, within a neighbourhood of $T^*$,
\begin{align}
\frac{1}{2}\|\nabla g(X)\|_F^2 \ge \mu\bigl(g(X)-f(T^*)\bigr)
\end{align}
for some $\mu>0$. This inequality bounds the population objective gap by the squared gradient norm and yields local linear convergence of gradient descent.

\begin{theorem}\label{thm:local-pl-radius}
Let $X^*\in\mathcal C_B$ with $T^*=X^*X^{*\top}\in\mathcal D_B^{\rho^*}$ of rank $d$, and assume $\lambda_d(T^*)>2B/(\sqrt2-1)$. Let $\bar\epsilon_B$ and $r_{\mathrm{PL}}$ be the constants of Lemma~\ref{lem:off-full}. Then for every $X\in\mathcal C_B$ with $XX^\top\in\mathcal D_B^{\rho^*}$ and $\|XX^\top-T^*\|_F\le r_{\mathrm{PL}}$,
\begin{enumerate}
\item[(i)] $\sigma_{\min}(X)\ge\tfrac12\sqrt{\lambda_d(T^*)}$, and
\item[(ii)] $\tfrac12\|\nabla g(X)\|_F^2\ge\mu\,\big(g(X)-g^*\big)$ with $\mu:=2(\sqrt2-1)\,\bar\epsilon_B^{\,2}\,\lambda_d(T^*)$.
\end{enumerate}
\end{theorem}
\begin{proof}
Appendix~\ref{app:local-pl-radius}.
\end{proof}

\subsection{cASE initializer lies in the PL region}
\label{subsec:cASE-in-region}

The PL result above is deterministic. We now show the conditions under which cASE of Theorem~\ref{thm:case-bias-variance} enters this population PL radius.

\begin{corollary}\label{cor:init-via-bias-variance}
Assume the conditions of Theorem~\ref{thm:local-pl-radius} and let $\eta\in(0,1)$. If
\begin{align}
\mathbb E\|\hat T_0-T^*\|_F^2\le\eta\,r_{\mathrm{PL}}^2, \label{eq:entry-cond}
\end{align}
 then with probability at least $1-\eta$, $\|\hat T_0-T^*\|_F\le r_{\mathrm{PL}}$. If the embedding $\hat X_0$ with $\hat X_0\hat X_0^\top=\hat T_0$ lies in $\mathcal C_B$ and $\hat T_0\in\mathcal D_B^{\rho^*}$, the conclusions of Theorem~\ref{thm:local-pl-radius} hold at $\hat X_0$.
\end{corollary}
\begin{proof}
Appendix~\ref{app:init}.
\end{proof}

Under a fixed latent signal the MSE does not vanish (Corollary~\ref{cor:case-fixed-floor}) while $r_{\mathrm{PL}}$ is of the same order as $\|T^*\|_F$, so \eqref{eq:entry-cond} is a comparison of constants that need not hold at any $n$. Under a shrinking signal it holds eventually.

\begin{corollary}\label{cor:shrinking-entry}
Assume the conditions of Corollary~\ref{cor:case-shrinking}, fix $B\ge|\rho^*|+1$, and let $\eta\in(0,1)$. Then there is $n_0$ such that for all $n\ge n_0$ the conditions of Theorem~\ref{thm:local-pl-radius} hold, $\mathbb E\|\hat T_0-T^*\|_F^2\le\eta\,r_{\mathrm{PL}}^2$, and hence $\|\hat T_0-T^*\|_F\le r_{\mathrm{PL}}$ with probability at least $1-\eta$.
\end{corollary}
\begin{proof}
Appendix~\ref{app:init}.
\end{proof}

\begin{corollary}\label{cor:linear-conv}
Assume the conditions of Theorem~\ref{thm:local-pl-radius}, let $L_g:=n(B/2+1)$ and $\mu$ be as in the theorem, and let $r_{\mathrm{GD}}:=2\sqrt{\bar\epsilon_B}\,r_{\mathrm{PL}}$. Consider gradient descent on the population objective,
\begin{align}
X^{(t+1)}=X^{(t)}-s\,\nabla g(X^{(t)}),\qquad 0<s\le\min\{L_g^{-1},\mu^{-1}\},
\end{align}
from $X^{(0)}\in\mathcal C_B$ with $X^{(0)}X^{(0)\top}\in\mathcal D_B^{\rho^*}$ and $\|X^{(0)}X^{(0)\top}-T^*\|_F\le r_{\mathrm{GD}}$. If every iterate satisfies $X^{(t)}\in\mathcal C_B$ and $X^{(t)}X^{(t)\top}\in\mathcal D_B^{\rho^*}$, then for all $t\ge0$,
\begin{align}
g(X^{(t)})-g^*&\le(1-s\mu)^t\big(g(X^{(0)})-g^*\big),\\
\|X^{(t)}X^{(t)\top}-T^*\|_F&\le\frac{(1-s\mu)^{t/2}}{2\sqrt{\bar\epsilon_B}}\,\|X^{(0)}X^{(0)\top}-T^*\|_F .
\end{align}
\end{corollary}
\begin{proof}
Appendix~\ref{app:linear}.
\end{proof}

\subsection{Partial observations}

The preceding results concern the fully observed network. We now look at the probability recovery under masked likelihood when only the entries with $M_{ij}=1$ enter the objective. Throughout, the intercept is fixed at $\rho^*$ and the mask has independent $\mathrm{Bernoulli}(\alpha)$ entries, and the estimator is a global minimizer of the masked negative log-likelihood over the bounded-logit rank-$d$ set $\mathcal N_B$.

The proof compares the masked likelihood at the minimizer and at the truth. The logistic curvature on $[-B,B]$ lower-bounds the gap by the observed squared error, and the noise enters through the operator norm of $M\circ(A-P^*)$, which is of order $\sqrt{n\alpha\log n}$ (Lemma~\ref{lem:Z-op}). Converting the observed error to the full error requires that the mask carries constant fraction of the squared error of any difference of two feasible fits, this restricted sampling condition is stated in \eqref{eq:rs} as an assumption on the realized mask.

\begin{theorem}\label{thm:per-entry-rip}
Fix $\rho^*$ as in Section~\ref{sec:pl} and assume $X^*\in\mathcal N_B$. Let $M_{ij}\overset{\rm iid}{\sim}\mathrm{Bernoulli}(\alpha)$ for $i<j$, independent of $A$, and let $\widehat X\in\arg\min_{X\in\mathcal N_B}\ell(X,\rho^*)$. With $\widehat P=\sigma(\rho^*\mathbf1\mathbf1^\top+\widehat X\widehat X^\top)$, $P^*=\sigma(\rho^*\mathbf1\mathbf1^\top+X^*X^{*\top})$ and $L:=\log(2n/\eta)$, suppose $n\alpha\ge c_0L$ and $\tau_0^2:=C_2B^2\,dnL/\alpha$. Then there is $C_0$, depending only on $C_2$, such that with probability at least $1-\eta$ over $(M,A)$ the following holds: if $M$ satisfies
\begin{align}
\|M\circ K\|_F^2\ \ge\ \tfrac\alpha2\,\|K\|_F^2\quad\text{for all symmetric $K$ with }\operatorname{rank}K\le2d,\ \|K\|_\infty\le2B,\ \|K\|_F\ge\tau_0, \label{eq:rs}
\end{align}
then
\begin{align}
\frac{1}{n(n-1)}\,\|\widehat P-P^*\|_{F,\mathrm{off}}^2\ \le\ \frac{C_0}{\epsilon_B^{2}}\;\frac{d\,L}{\alpha\,n}.
\end{align}
\end{theorem}
\begin{proof}
Appendix~\ref{app:masked-mle}.
\end{proof}

\section{Numerical Experiments}

\subsection{Simulation Study}\label{sec:experiments}

We assess the performance of the proposed MLE refinement  under three simulation settings, varying network size, graph sparsity, and observation sparsity. In the block-structured  settings, we compare the MLE with ASE \citep{athreya2018statistical}, cASE, the Gradient method \citep{gradRDPG}, and missSBM \citep{gaucher2021}, while in the graphon setting we focus on the improvement over cASE.

\begin{enumerate}
    \item \textbf{Five block SBM:}
    We generate five equal-sized communities from the two-dimensional centred centroids with $\rho^*=0$
    \[
    \nu=
    \begin{bmatrix}
    0.3142&0.4732&0.8032&-2.0628&0.4722\\
    -0.9696&0.7574&-0.5436&0.6084&0.1474
    \end{bmatrix},
    \qquad B=\sigma(\nu^\top\nu).
    \]
    We consider \(n\in\{300,500,700,1000,1500,2000\}\) and observation probabilities
    \(\alpha\in\{0.7,0.8,0.9\}\). For MSE, block probabilities are reconstructed from the estimated clusters and centroids; AUC is evaluated on the missing entries.
    \begin{figure}[!t]
    \centering
    \setlength{\tabcolsep}{2pt}
    \begin{tabular}{@{}ccc@{}}
    \includegraphics[width=.32\textwidth]{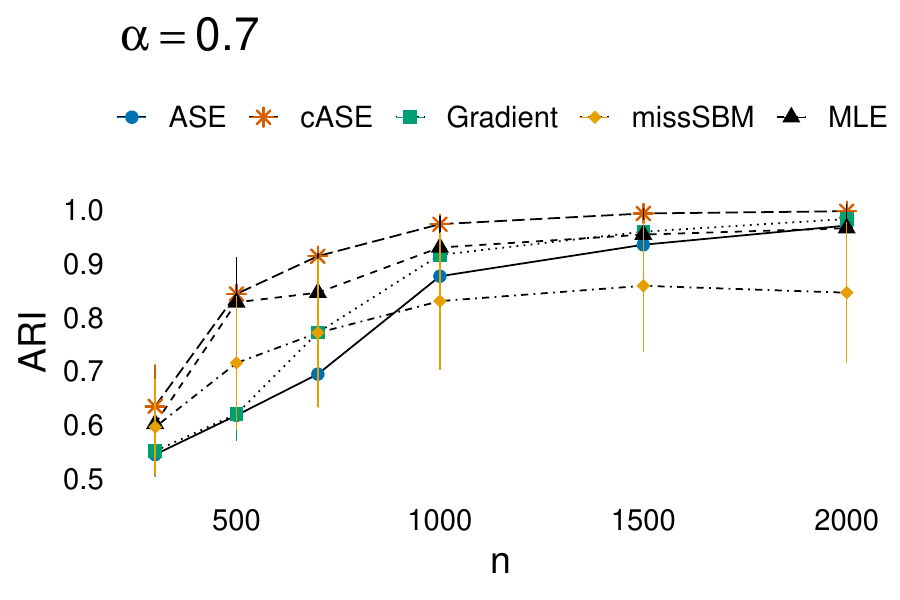} &
    \includegraphics[width=.32\textwidth]{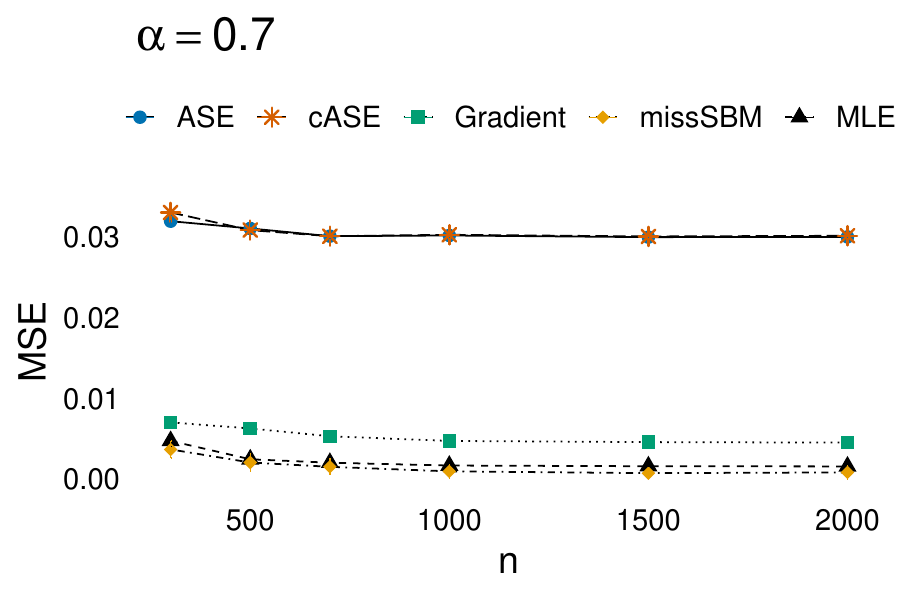} &
    \includegraphics[width=.32\textwidth]{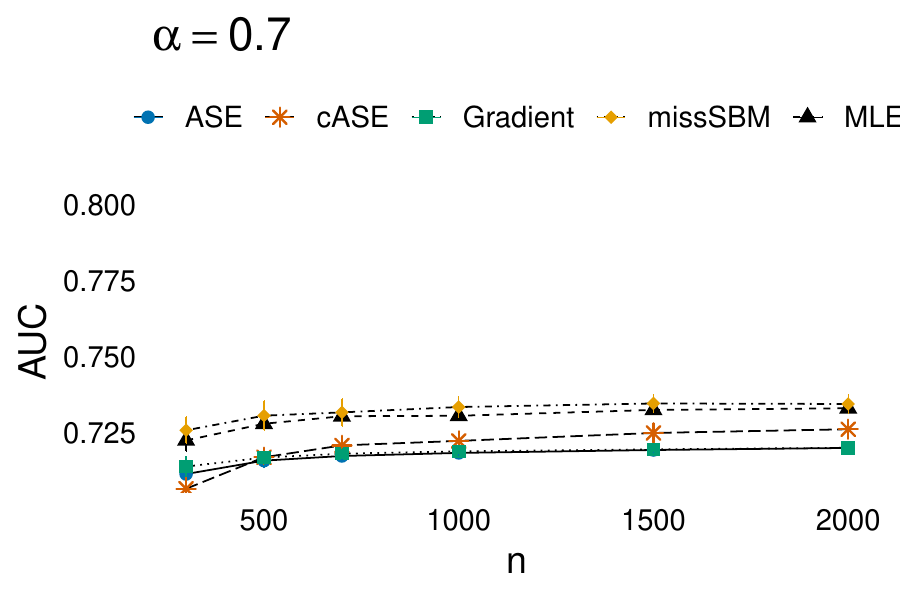}\\[2pt]
    \includegraphics[width=.32\textwidth]{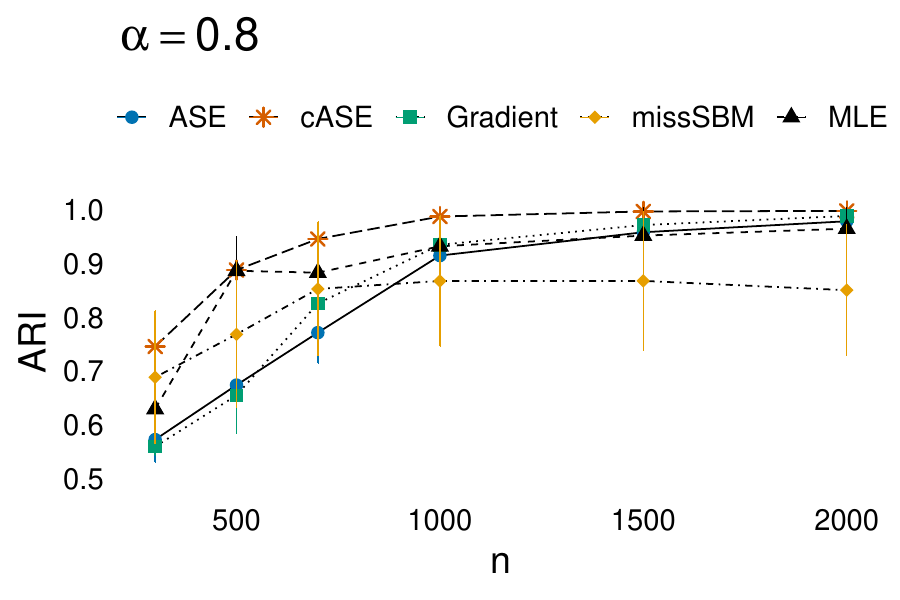} &
    \includegraphics[width=.32\textwidth]{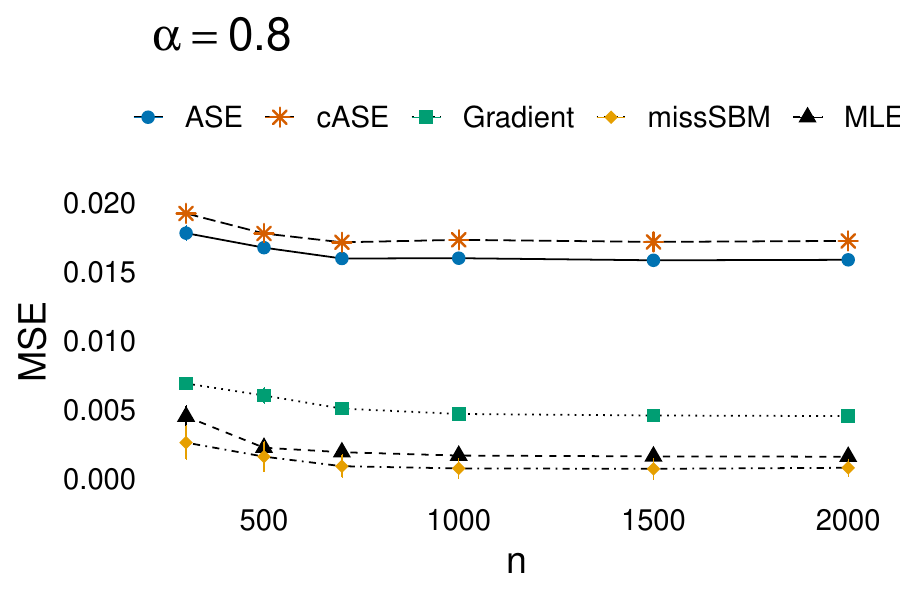} &
    \includegraphics[width=.32\textwidth]{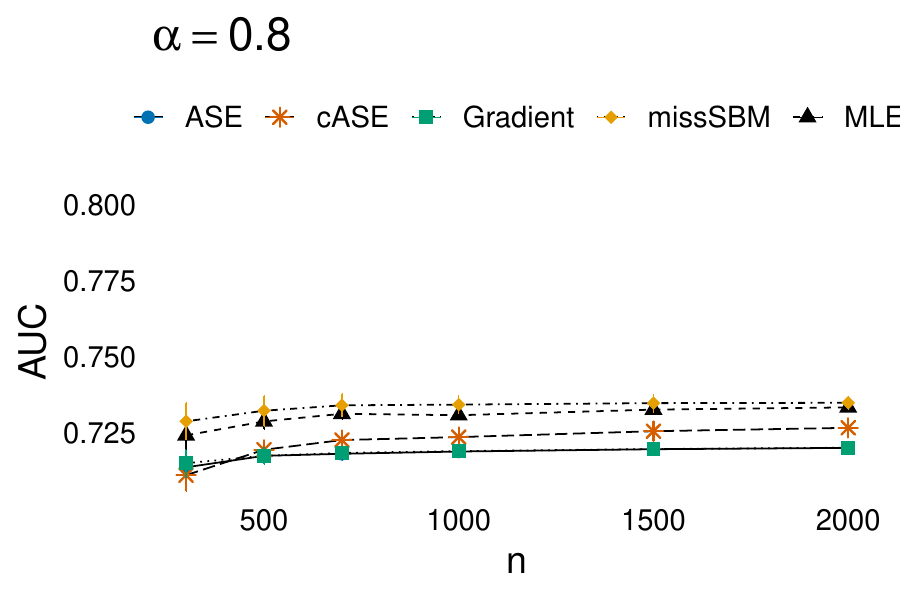}\\[2pt]
    \includegraphics[width=.32\textwidth]{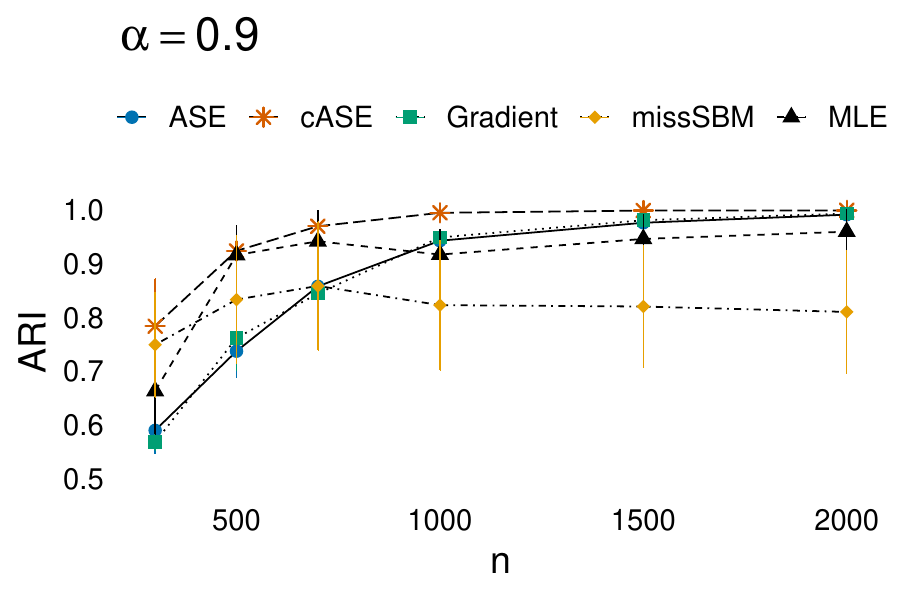} &
    \includegraphics[width=.32\textwidth]{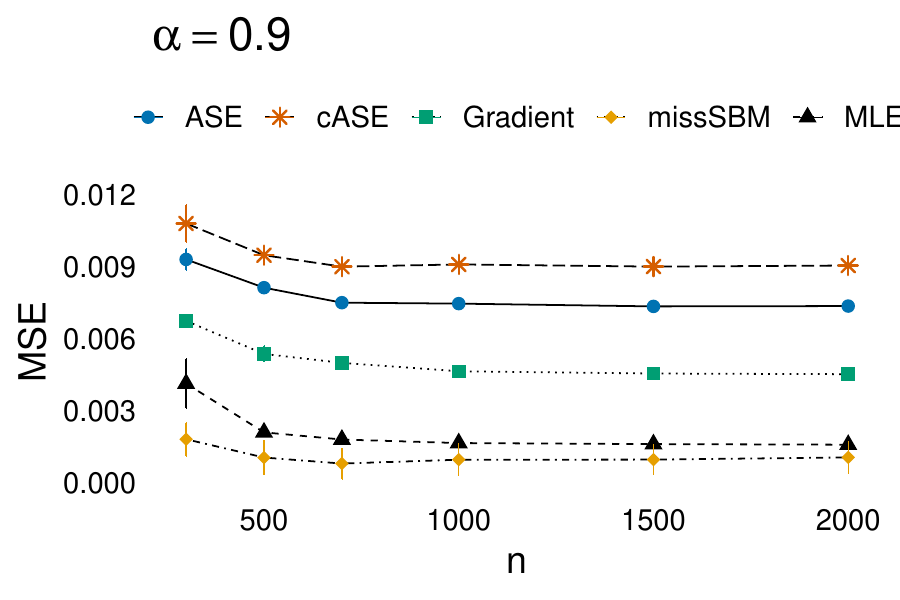} &
    \includegraphics[width=.32\textwidth]{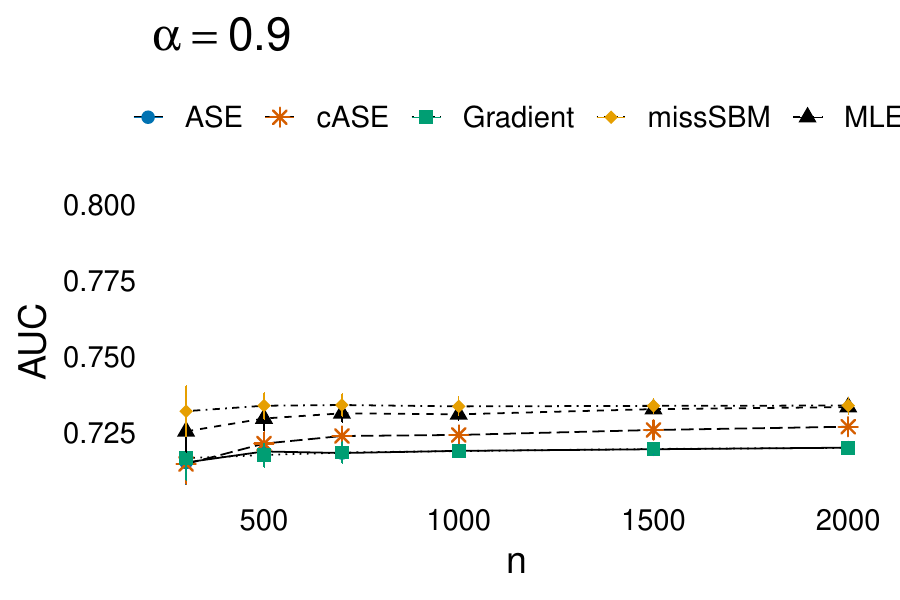}
    \end{tabular}
    \caption{ARI, MSE, and AUC (columns) for the five-block SBM with observation probabilities
    \(\alpha=0.7,0.8,0.9\) (rows).}
    \label{fig:five_block}
    \end{figure}

    \item \textbf{Graph sparsity:} Next, we vary graph sparsity with five equal-sized blocks,
    \[
    \nu=
    \begin{bmatrix}
    0.90&0.27&-0.72&-0.72&0.27\\
    0&0.85&0.52&-0.52&-0.85
    \end{bmatrix},
    \qquad Q(\rho)=\sigma(\nu^\top\nu+\rho).
    \]
    We fix \(n=300\), vary \(\rho\in\{-2,-1,0,1\}\), and consider
    \(\alpha\in\{0.5,1\}\).

    \begin{figure}[t]
    \centering
    \begin{subfigure}[t]{0.32\textwidth}
      \centering
      \includegraphics[width=\linewidth]{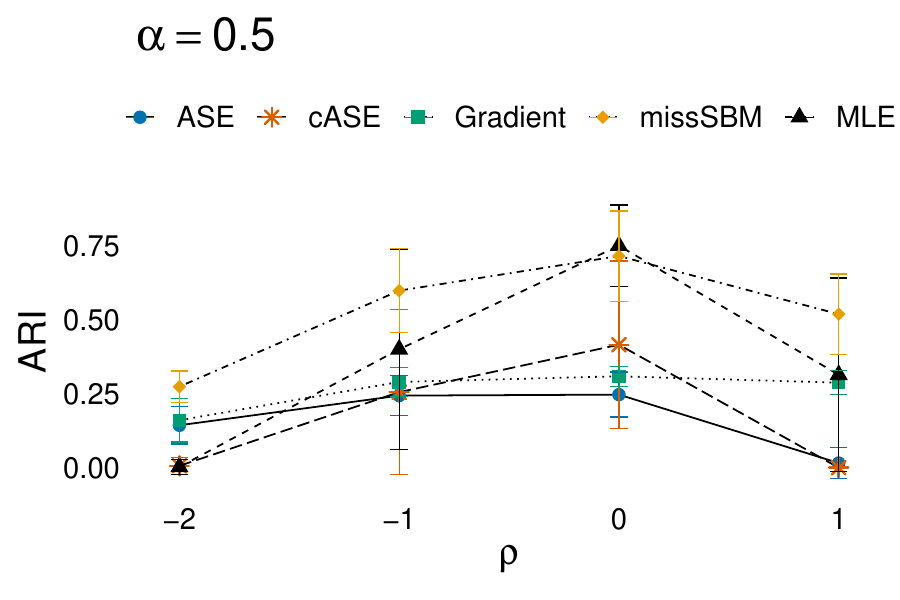}
      \caption{ARI ($\alpha=0.5$)}
    \end{subfigure}\hfill
    \begin{subfigure}[t]{0.32\textwidth}
      \centering
      \includegraphics[width=\linewidth]{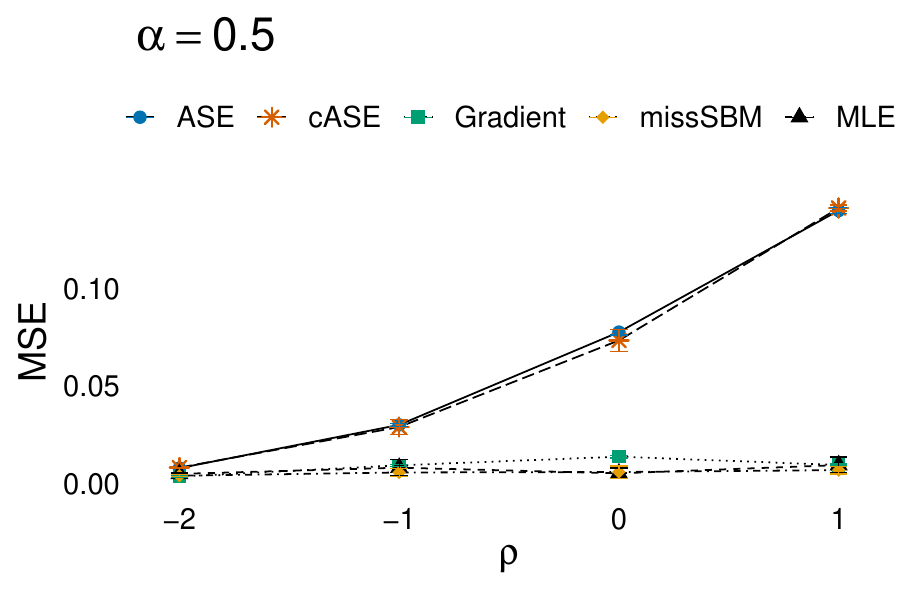}
      \caption{MSE ($\alpha=0.5$)}
    \end{subfigure}\hfill
    \begin{subfigure}[t]{0.32\textwidth}
      \centering
      \includegraphics[width=\linewidth]{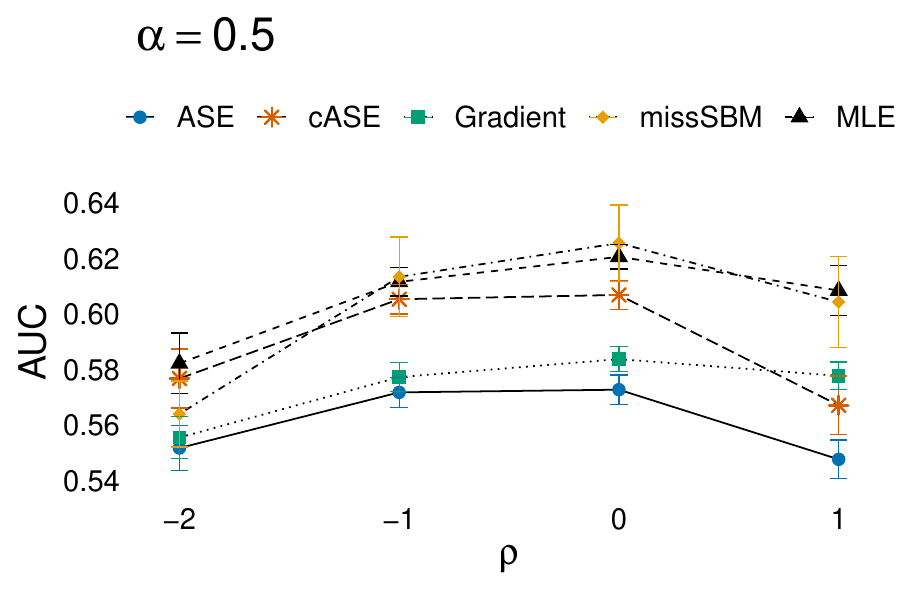}
      \caption{AUC ($\alpha=0.5$)}
    \end{subfigure}
    
    \vspace{0.5ex}
    
    \begin{subfigure}[t]{0.48\textwidth}
      \centering
      \includegraphics[width=\linewidth]{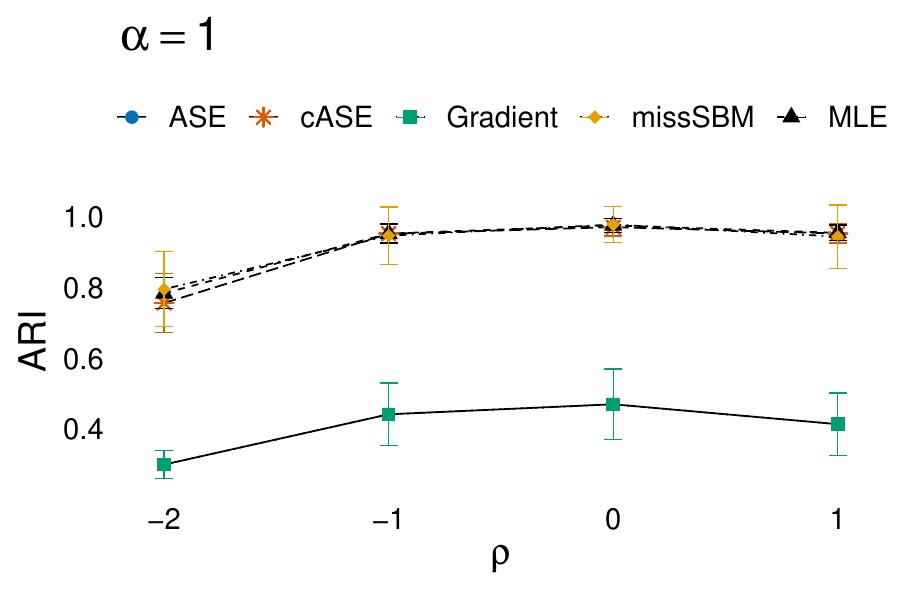}
      \caption{ARI ($\alpha=1$)}
    \end{subfigure}\hfill
    \begin{subfigure}[t]{0.48\textwidth}
      \centering
      \includegraphics[width=\linewidth]{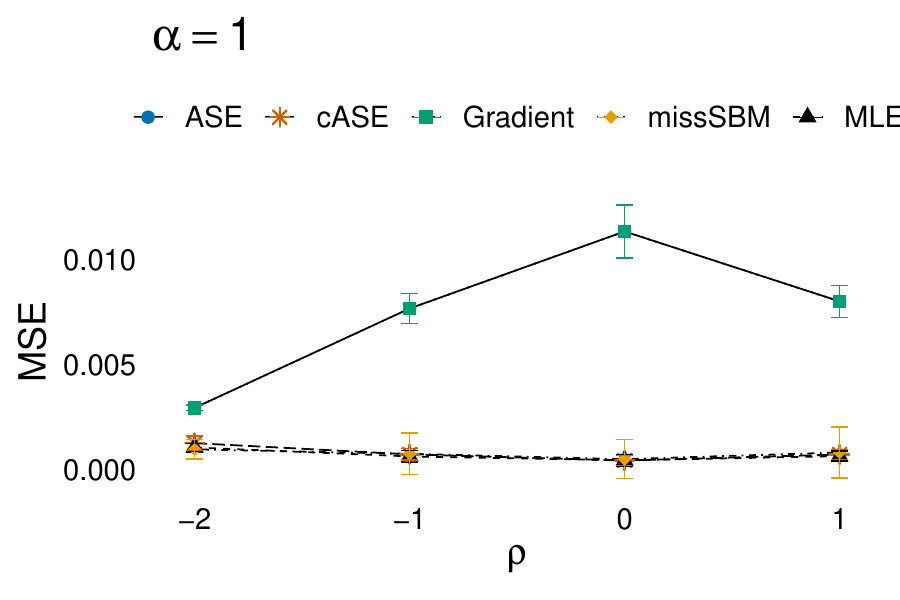}
      \caption{MSE ($\alpha=1$)}
    \end{subfigure}
    
    \caption{Performance across graph-sparsity levels. Top row: ARI, MSE, and AUC for $\alpha=0.5$. Bottom row: ARI and MSE under full observation ($\alpha=1$).}
    \label{fig:simulation_sparsity}
    \end{figure}
    
    \item \textbf{Graphon experiment:} Finally, we sample \(x_i\overset{\mathrm{iid}}{\sim} \mathcal N(0,0.5I_2)\), recenter the positions so that \(\sum_i x_i=0\), and generate  $P^\star_{ij}=\sigma(x_i^\top x_j)$. We compare cASE with  its MLE refinement for \(n\in\{100,200,300\}\) and \(\alpha\in\{0.1,\ldots,0.9\}\). Missing edges are ranked  using the estimated edge probabilities. The corresponding  results are presented in Figure~\ref{fig:graphon}, where  the MLE consistently attains a higher AUC than cASE,  with the difference in probability-matrix estimation accuracy narrowing as $\alpha$ approaches one.

    \begin{figure}[t]
    \centering
    \begin{subfigure}[t]{0.32\textwidth}
      \centering
      \includegraphics[width=\linewidth]{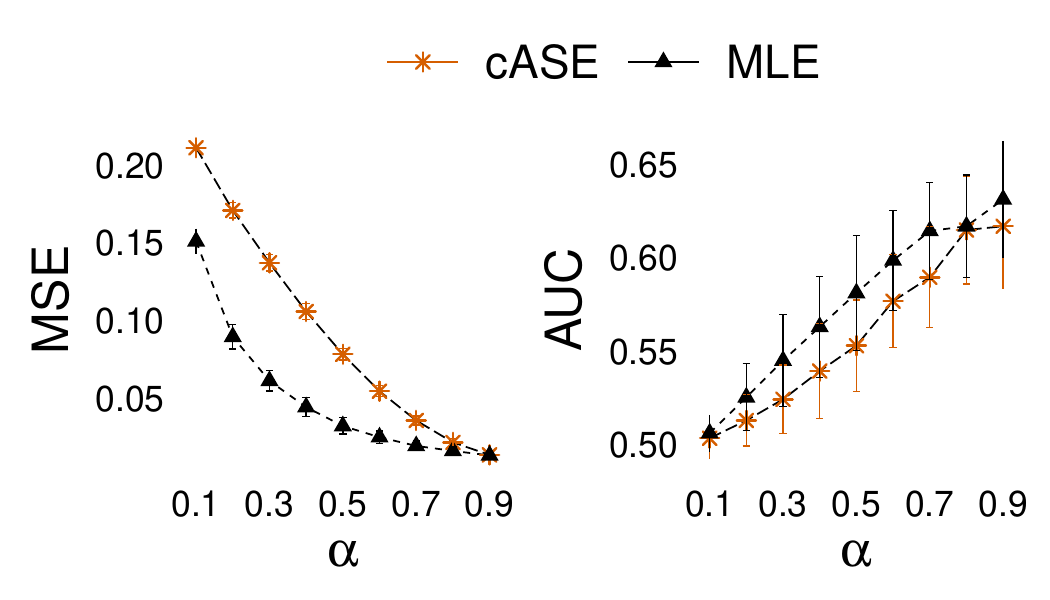}
      \caption{$n=100$}
    \end{subfigure}\hfill
    \begin{subfigure}[t]{0.32\textwidth}
      \centering
      \includegraphics[width=\linewidth]{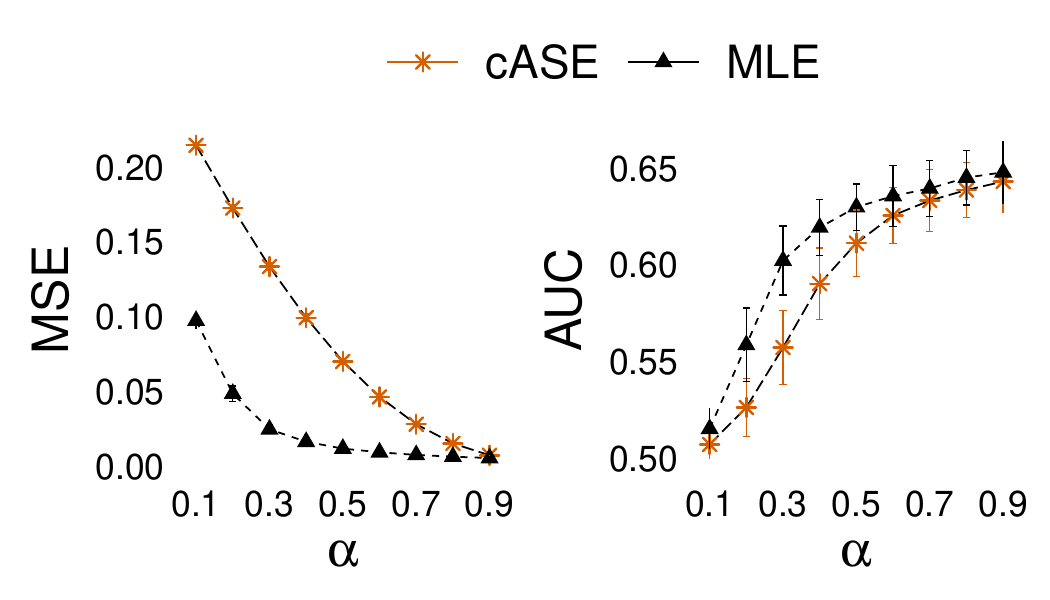}
      \caption{$n=200$}
    \end{subfigure}\hfill
    \begin{subfigure}[t]{0.32\textwidth}
      \centering
      \includegraphics[width=\linewidth]{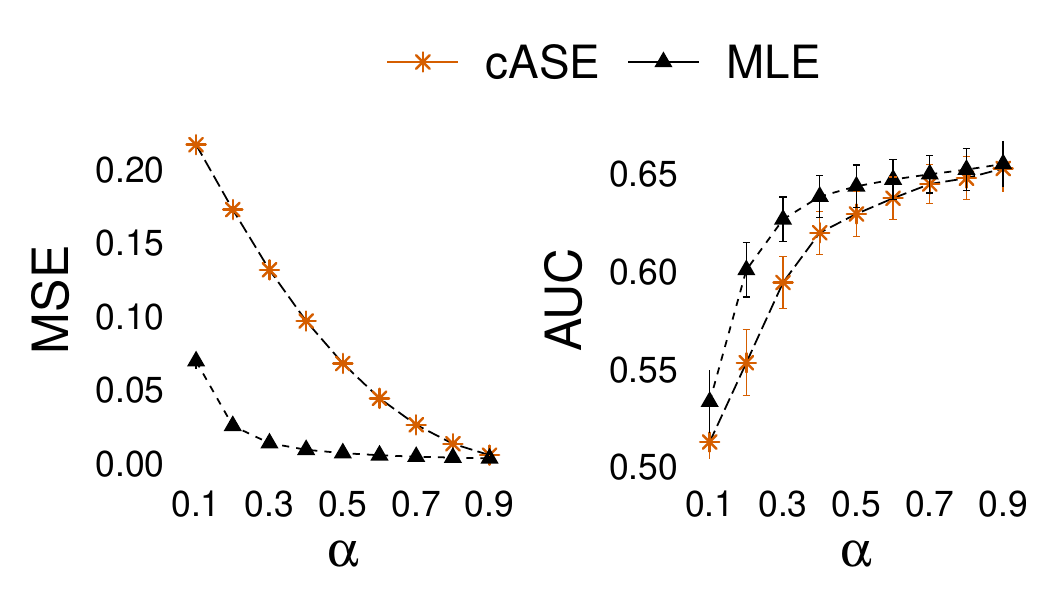}
      \caption{$n=300$}
    \end{subfigure}
    \caption{MSE and AUC for cASE and MLE across observation probabilities and network sizes $n\in\{100,200,300\}$.}
    \label{fig:graphon}
    \end{figure}
\end{enumerate}

All results are averaged over 100 replications, and latent dimensions are selected by profile likelihood \citep{zhu2006automatic}. In the block-structured settings, latent positions are clustered using Gaussian mixtures, while missSBM is supplied with the true number of blocks. We report the adjusted Rand index (ARI), probability-matrix mean squared error (MSE), and AUC on missing entries.

Across the three experiments (Figures~\ref{fig:five_block}, \ref{fig:simulation_sparsity}, and \ref{fig:graphon}), the methods that account for the observation mask estimate the probability matrix more accurately than their spectral counterparts. In the five-block experiment, the MSE of ASE and cASE appears to plateau as $n$ increases. The MLE is comparable to missSBM, which is correctly specified in the block-structured settings and supplied with the true number of blocks, and more accurate than cASE, with the gap narrowing as $\alpha$ approaches one.

For clustering, cASE attains the highest ARI in the five-block experiment, where likelihood refinement does not further improve its performance. In the sparsity experiment, cASE, the MLE, and missSBM perform similarly under full observation, whereas ASE is markedly less accurate. Under partial observation, missSBM is generally the most accurate.

For link prediction, the differences in AUC among the competing methods are relatively small, with the MLE and missSBM generally attaining the highest values. In the graphon experiment (Figure~\ref{fig:graphon}), the MLE consistently attains a higher AUC than cASE across all considered settings.

\subsection{Application to Real Data}

This section demonstrates the performance of the proposed methodology on two real-world datasets with underlying block structure and structured missingness. 
The first application uses disruption events in London transport network whether the network models can identify backup service links between affected stations pairs. We formulate this as a link prediction problem, holding out station pairs affected by disruptions, fitting models on the remaining network and evaluating predictions against known backup services.
The second uses Caltech and Rice university networks from Facebook100 dataset, where the network is constructed from node covariates and the partial observation comes from missing covariate information. We assess community recovery and in-sample fit, and discuss the plausibility of fitted values for unobserved edges using underlying Facebook friendship network.


\subsubsection{London transport disruption }

Here, we use the London Multiplex Transportation Network dataset of \citet{LDN_underground}, recorded in 2013 from official Transport for London (TFL) records which were manually cross-checked. The dataset contains 369 stations, represented as nodes with geographical coordinates, and undirected weighted edges encoding existing transport connections between stations. This multiplex network consists of three layers: a weighted aggregation of the 11 London Underground lines, the London Overground network, and the Docklands Light Railway (DLR). The edge list labels each connection by service, allowing us to construct 13 service-specific layers: 11 Underground lines, Overground, and DLR. The dataset also includes 325 real disruption events, collected from Twitter, with the affected service and corresponding disrupted network snapshot recorded for each event.

\begin{figure}[h]
    \centering
    \includegraphics[width=0.8\textwidth]{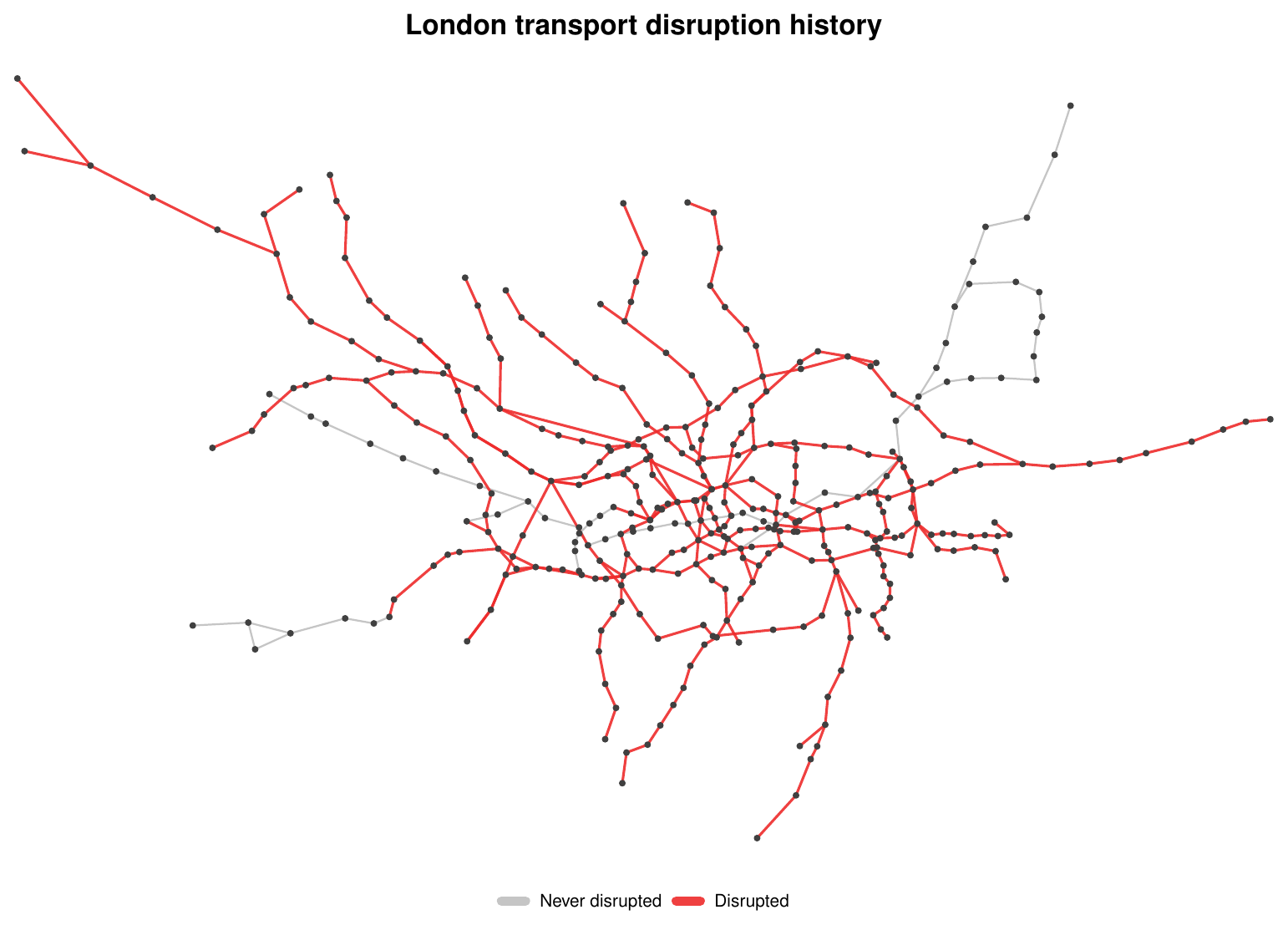}
   \caption{Physical London transport network comprising 369 stations and 430 unique segments across Underground, Overground, and DLR services. Red segments were affected in at least one of the 325 recorded disruption events, while grey segments were not affected.}
    \label{fig:london-geo}
\end{figure}

The original network gives an edge if the stations are consecutive stops leading to an extremely sparse network. For our prediction task, however, the relevant relationship is whether two stations share a service, even if they are not consecutive stops. We therefore construct a \textit{common-service projection}. Let $Z\in\{0,1\}^{n\times L}$ be the station-service membership matrix, where $n=369$, $L=13$, and $Z_{i\ell}=1$ if station $i$ is served by service $\ell$. The entry
\[
(ZZ^\top)_{ij}=\sum_{\ell=1}^{L} Z_{i\ell}Z_{j\ell}
\]
counts the number of services shared by stations $i$ and $j$. We define the baseline adjacency matrix by
\begin{equation}
A^{(0)}_{ij} = \mathbf{1}\!\left\{(ZZ^\top)_{ij}>0\right\}, \qquad i\neq j,
\end{equation}

\begin{figure}[h]
    \centering

    \begin{subfigure}[t]{0.49\textwidth}
        \centering
        \includegraphics[width=\linewidth]{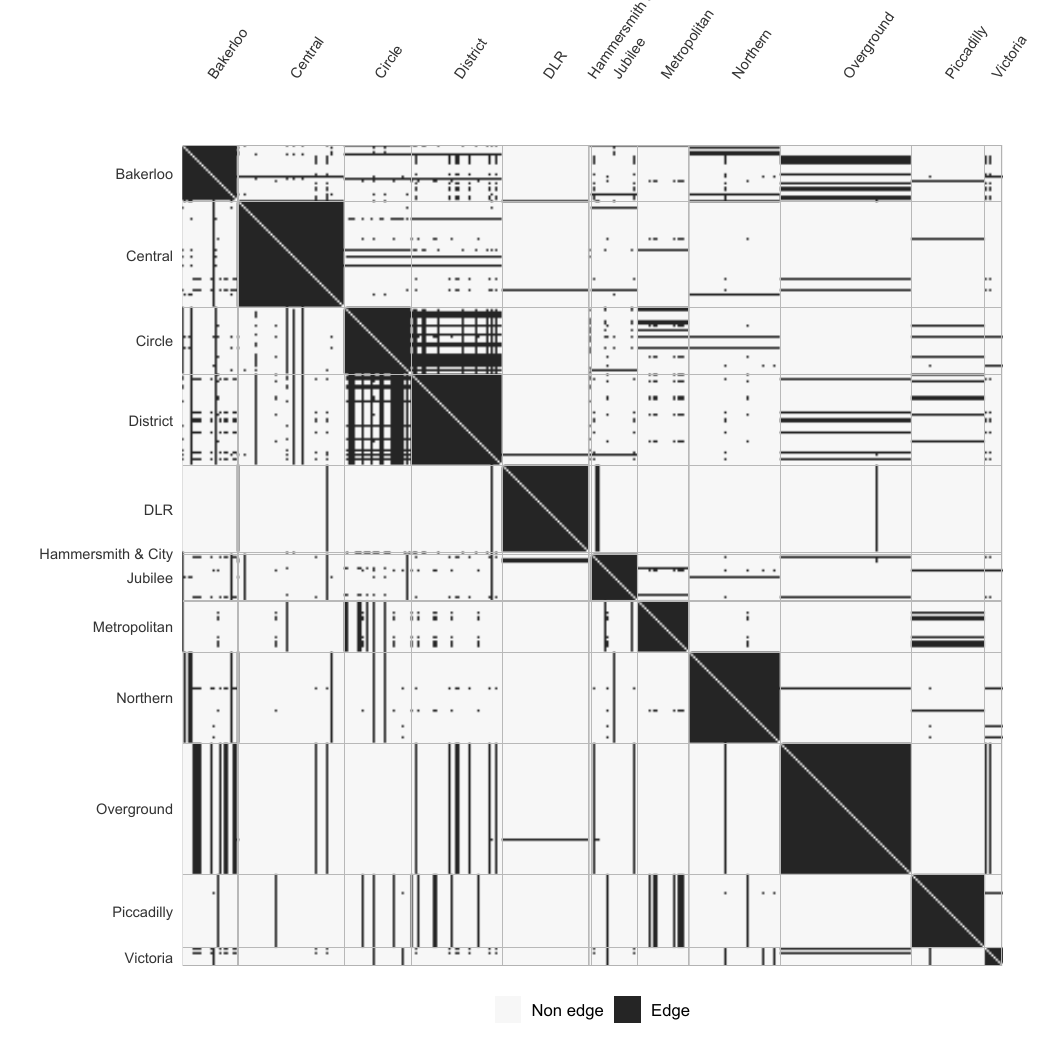}
        \caption{Common line}
        \label{fig:london-baseline-heatmap}
    \end{subfigure}
    \hfill
    \begin{subfigure}[t]{0.49\textwidth}
        \centering
        \includegraphics[width=\linewidth]{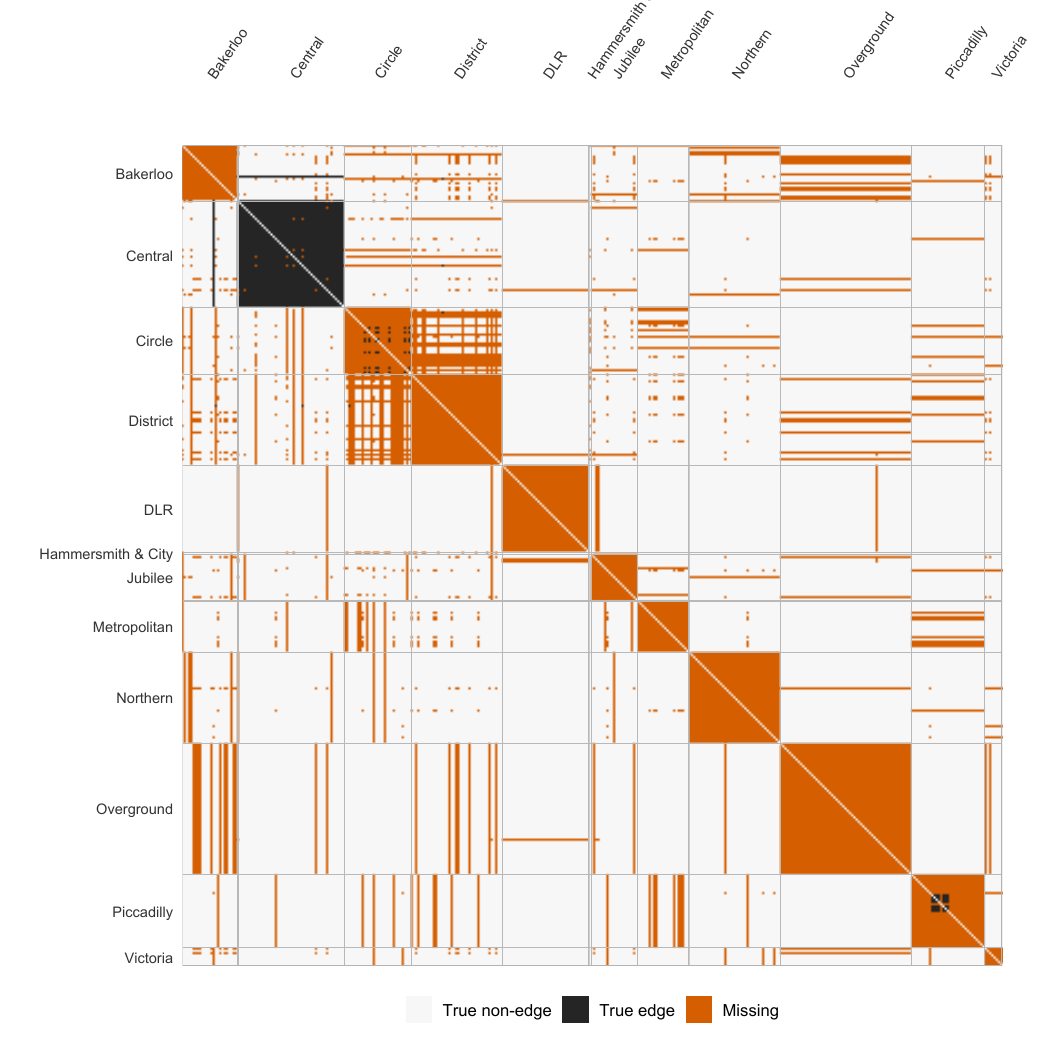}
        \caption{Disruptions}
        \label{fig:london-disruption-heatmap}
    \end{subfigure}

    \caption{
       Adjacency structure of the direct-service network, with stations ordered by line. (a) Adjacency matrix: dark cells indicate stations that share at least one common service, white cells indicate none; the block-diagonal pattern reflects line membership, with off-diagonal dark cells corresponding to interchange stations. (b) Disruption: white cells are non-edges, dark cells are edges, and red cells are edges held out as disruption.
    }
    \label{fig:london-heatmaps}
\end{figure}

For each event $r\in\{1,\ldots,325\}$, let $\ell_r$ be the disrupted service. We compare the disrupted snapshot with the corresponding undisrupted service-specific physical network to identify the affected segments. After removing these segments, we recompute connected components within service $\ell_r$. Let $\mathcal T_r$ denote the set of station pairs that were connected through $\ell_r$ before the disruption but lie in different connected components afterwards. These are the station pairs whose links are held out for the event.

\begin{figure}[!t]
\centering
\definecolor{LondonBlue}{HTML}{1D5B99}
\definecolor{LondonOrange}{HTML}{A85111}
\definecolor{LondonRed}{HTML}{B83245}
\definecolor{LondonInk}{HTML}{182234}
\definecolor{LondonGrey}{HTML}{677387}

\resizebox{\linewidth}{!}{%
\begin{tikzpicture}[
    station/.style={circle, draw=LondonInk, fill=white, text=LondonInk,
        line width=.7pt, minimum size=6mm, inner sep=0pt, font=\small\bfseries},
    heading/.style={font=\small\bfseries, text=LondonInk},
    legend label/.style={anchor=west, font=\footnotesize, text=LondonInk},
    blue service/.style={draw=LondonBlue, line width=1.5pt},
    orange service/.style={draw=LondonOrange, line width=1.5pt},
    projected edge/.style={draw=LondonGrey, line width=1.25pt},
    added edge/.style={draw=LondonInk, line width=1.7pt},
    closed segment/.style={draw=LondonRed, line width=1.5pt,
        dash pattern=on 3pt off 2.5pt}
]
    \foreach \panel/\offset/\titletext in {
        p/0/{(a) Physical network},
        q/5.25/{(b) Common-service projection},
        r/10.5/{(c) After disruption}
    } {
        \begin{scope}[xshift=\offset cm]
            \node[heading] at (0,1.72) {\titletext};
            \node[station] (\panel-A) at (-1.85,0) {A};
            \node[station] (\panel-B) at (0,.95) {B};
            \node[station] (\panel-C) at (1.85,0) {C};
            \node[station] (\panel-D) at (0,-.95) {D};
        \end{scope}
    }


    \draw[blue service]   (p-A) -- (p-B) -- (p-C);
    \draw[orange service] (p-A) -- (p-D) -- (p-C);

    \draw[projected edge] (q-A) -- (q-B) -- (q-C) -- (q-D) -- (q-A);
    \draw[added edge]     (q-A) -- (q-C);

    \draw[blue service]   (r-A) -- (r-B);
    \draw[orange service] (r-A) -- (r-D) -- (r-C);
    \draw[closed segment] (r-B) -- (r-C);

    \draw[blue service]   (1.12,-1.85) -- (1.72,-1.85)
        node[legend label] {Blue service};
    \draw[orange service] (3.87,-1.85) -- (4.47,-1.85)
        node[legend label] {Orange service};
    \draw[closed segment] (6.82,-1.85) -- (7.42,-1.85)
        node[legend label] {Disrupted segment};
\end{tikzpicture}%
}
\caption{Toy example of backup-service prediction. (a) Physical edges connect consecutive stops on the blue and orange services. (b) The common-service projection connects stations that share a service, adding the edge A--C. (c) Disrupting B--C disconnects A--C and B--C within the blue service, giving the masked entries $\mathcal{T}_r=\{(A,C),(B,C)\}$. Only $(A,C)$ has a backup because both stations are served by the orange service.}\label{fig:london-backup}
\end{figure}
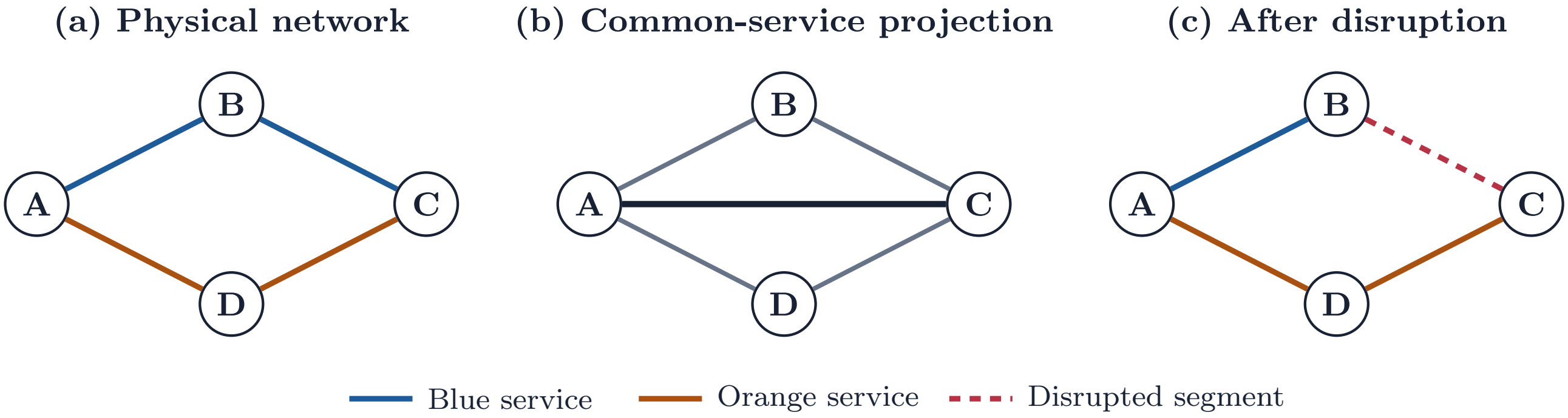


For each $(i,j)\in\mathcal T_r$, the prediction target is whether another shared service exists:
\begin{equation}\label{eq:backup}
Y_{ij}^{(r)}=\mathbf{1}\!\left\{\sum_{\ell\ne\ell_r}Z_{i\ell}Z_{j\ell}>0\right\}.
\end{equation}
A value of 1 indicates at least one alternative shared service; 0 indicates none. Because every pair in $\mathcal T_r$ already shares the disrupted service $\ell_r$, this is equivalent to
\begin{equation}\label{eq:backup_simplified}
Y_{ij}^{(r)}=\mathbf{1}\{(ZZ^\top)_{ij}\ge 2\},\qquad (i,j)\in\mathcal T_r.
\end{equation}
Figure~\ref{fig:london-backup} illustrates how the common-service projection is constructed, how a segment disruption determines the masked pairs $\mathcal{T}_r$, and how an alternative shared service gives a pair a positive backup label. Under this construction, the label remains positive even if that alternative service is disrupted.

Hence the target is the same whenever a pair appears in multiple events. Taking the union $\mathcal U=\bigcup_{r=1}^{325}\mathcal T_r$ and removing duplicates leads to 10,523 distinct held-out station pairs, of which 488 have a backup service.

Rather than fitting a separate model for each event, we combine all held-out pairs into a single mask:
\begin{equation}\label{eq:mask}
M_{ij}=\begin{cases}0,&(i,j)\in\mathcal U,\\1,&(i,j)\notin\mathcal U,\end{cases}\qquad i\ne j.
\end{equation}
The models are fitted to the baseline common-service network $A^{(0)}$ using only entries for which $M_{ij}=1$. For evaluation, the held-out binary labels are $Y_{ij}=\mathbf{1}\{(ZZ^\top)_{ij}\ge2\}$ for $(i,j)\in\mathcal U$. In particular, held-out labels are not used during fitting. If a completed target matrix is needed for implementation, it can be written as
\begin{equation}\label{eq:target}
A^{\mathrm{target}}=M\odot A^{(0)}+(1-M)\odot Y,
\end{equation}
where $Y$ needs to be specified only on $\mathcal U$.

\begin{table}[!t]
\centering
\caption{Community recovery and link prediction for all five methods on the London transport disruption.}
\label{tab:london_results}
\sisetup{detect-weight=true,detect-inline-weight=math}
\begin{tabular}{l S[table-format=1.3] S[table-format=1.3] S[table-format=1.3] S[table-format=1.3]}
\toprule
Method & {ARI (fully observed)} & {AUC} & {MSE} & {prAUC}\\
\midrule
ASE      & 0.627 & 0.504 & 0.045 & 0.088\\
CASE     & 0.713 & 0.686 & {\bfseries 0.043} & 0.135\\
Gradient & 0.742 & 0.518 & 0.045 & 0.091\\
MLE      & {\bfseries 0.825} & {\bfseries 0.783} & 0.046 & {\bfseries 0.188}\\
missSBM  & 0.764 & 0.699 & 0.045 & 0.133\\
\bottomrule
\end{tabular}
\end{table}

Table~\ref{tab:london_results} reports the adjusted Rand index (ARI) for community recovery, from fits to the fully observed network, and the ROC-AUC, precision--recall AUC (prAUC) and mean squared error (MSE) on the masked pairs. MLE attains the highest ARI (0.825). The reference label of each station is the first service listed for it in the data. Since interchange stations belong to several services, these labels simplify an overlapping structure, and even a method that recovers that structure need not attain an ARI of~1.

The link-prediction task is highly imbalanced: of the 10,523 held-out station pairs, 488 share an alternative service. MLE achieves the highest ROC-AUC (0.783) and prAUC (0.188) among the five methods, indicating the strongest ranking performance for identifying backup-service links.

The MLE is, however, the least well calibrated method. The direct-service network is a deterministic function of line membership rather than a noisy Bernoulli draw, after masking, only 1{,}212 edges remain among 57{,}373 observed pairs and the fitted intercept is driven to $\hat\rho=-25.18$, which pushes most predicted probabilities to explain zeroes. Calibration therefore barely separates the methods: the MSEs of all five lie between $0.043$ and $0.046$, close to the MSE $p(1-p)\approx0.044$ of a constant predictor among the masked entries. Ranking quality, as measured by AUC and prAUC, is the relevant criterion for identifying backup connections, and on that criterion the MLE is clearly best.


\subsubsection{Facebook100 dataset}

We use the Facebook100 collection \citep{traud2012social}, comprising Facebook friendship networks from 100 US universities collected in September 2005, together with node attributes including student status, gender, dormitory, graduation year, major, and high school. This collection has previously been used for covariate-assisted network inference \citep{roy2019likelihood,universal_latent,mele2023spectral,ma2022detecting}. Our objective is to assess community recovery and the prediction of missing links in networks constructed from partially observed node attributes. Specifically, we use dormitory and graduation year to construct an induced network, with the original Facebook friendship network providing supplementary evidence for assessing predictions on missing entries. We consider two networks of different sizes: Caltech ($n_0=769$) and Rice ($n_0=4087$).

For both networks, the adjacency matrix and observation mask are constructed using dormitory and graduation year:
\begin{align*}
A_{ij}
&= \mathbf{1}\{\text{same dormitory or same graduation year}\},\\
M_{ij}
&= \mathbf{1}\{A_{ij}=1
\text{ or both comparisons are observable}\}.
\end{align*}
A comparison is unobservable if either node has a missing value for the corresponding attribute. Nodes missing both attributes have entirely zero rows in $M$ and are excluded before fitting. Among the remaining nodes, we distinguish three types: nodes with both attributes recorded (type~A), dormitory only (type~B), and graduation year only (type~C). The missing entries ($M_{ij}=0$) correspond to pairs for which no shared attribute is established from the available data, but at least one attribute comparison is unobservable. These comprise type-A--type-B, type-A--type-C, type-B--type-B, type-C--type-C, and type-B--type-C pairs, subject to the available attribute values.

Every recorded edge is a true edge, corresponding to the $\beta=1$ case. The underlying adjacency matrix is defined by
\[
A^{\mathrm{true}}_{ij}
=
\mathbf{1}\{
\mathrm{dorm}_i=\mathrm{dorm}_j
\text{ or }
\mathrm{year}_i=\mathrm{year}_j
\},
\]
where the indicator is evaluated using the complete covariate values. The inferential objective is to estimate
$\Pr(A^{\mathrm{true}}_{ij}=1)$
for pairs with $M_{ij}=0$.

We compare five methods: adjacency spectral embedding (ASE), centered ASE (cASE), the gradient-based estimator, the proposed maximum likelihood estimator (MLE) initialized at cASE, and missSBM. For community recovery, the reference communities are defined by the joint (dormitory, graduation year) labels among type-A nodes. This yields 66 distinct communities across 569 nodes at Caltech and 101 communities across 3400 nodes at Rice. Restricting evaluation to communities containing at least three nodes leaves 531 nodes in 38 communities at Caltech and 3365 nodes in 73 communities at Rice.

For the four embedding-based methods, the estimated latent positions are clustered using a Gaussian mixture model (GMM), with the number of components selected by BIC over the ranges ($1,\ldots,50$) for Caltech and ($1,\ldots,80$) for Rice. Community recovery is evaluated using the Adjusted Rand Index (ARI), while the area under the ROC curve (AUC) measures fit on the observed entries ($M_{ij}=1$). The results are reported in Table~\ref{tab:facebook_ari}.

\begin{table}[ht]
\centering
\begin{tabular}{llrrr}
\hline
Network & Method & $\hat{K}$ & ARI & AUC \\
\hline
\multirow{5}{*}{Caltech}
 & ASE      & 17 & 0.577 & 0.906 \\
 & cASE     & 13 & 0.437 & 0.913 \\
 & Gradient & 19 & 0.529 & 0.906 \\
 & MLE      & 37 & 0.998 & 0.974 \\
 & missSBM  & 41 & \textbf{0.999} & \textbf{1.000} \\
\hline
\multirow{5}{*}{Rice}
 & ASE      & 13 & 0.321 & 0.865 \\
 & cASE     & 13 & 0.330 & 0.884 \\
 & Gradient & 36 & 0.660 & 0.892 \\
 & MLE      & 42 & 0.721 & 0.954 \\
 & missSBM  & 60 & \textbf{0.999} & \textbf{1.000} \\
\hline
\end{tabular}
\caption{Community recovery and in-sample fit for the Caltech and Rice networks. $\hat K$ denotes the number of GMM components selected by BIC for the four embedding-based methods. ARI is computed against joint (dormitory, graduation year) labels on the evaluation subset, while AUC is evaluated on observed entries ($M_{ij}=1$).}
\label{tab:facebook_ari}
\end{table}

Table~\ref{tab:facebook_ari} shows that MLE substantially improves community recovery and in-sample AUC relative to ASE, cASE, and the gradient-based estimator on both networks. The improvement in ARI is particularly pronounced at Caltech, where MLE achieves 0.998. However, missSBM attains the highest ARI and AUC on both networks, with values close to or equal to one.

We next examine predictions for the unobserved entries ($M_{ij}=0$). These correspond to pairs for which no shared dormitory or graduation year can be established from the recorded attributes, although one or both comparisons remain unresolved. For such pairs, $\widehat P_{ij}$ estimates the probability that the nodes share a dormitory or graduation year.

To summarise these predictions, we group missing entries according to the unordered pair of (dormitory, graduation year) profiles of their endpoints and average each method's predictions within each group. Table~\ref{tab:missing} reports the five groups with the highest and lowest mean MLE predictions for each network. Each row represents a collection of node pairs sharing the same two attribute profiles; consequently, different rows may contain pairs involving the same node.

\begin{table}[ht]
\centering
\caption{Groups of unobserved entries ($M_{ij}=0$) with the highest and lowest mean MLE predictions in each network. Each row represents node pairs with the same two (dormitory, graduation year) profiles, and reported values are averages over pairs in the group. ``--'' denotes a missing attribute.}
\label{tab:missing}
\small
\begin{tabular}{@{}lccccrrrrr@{}}
\toprule
& \multicolumn{2}{c}{Node $i$} & \multicolumn{2}{c}{Node $j$} & MLE & cASE & ASE & Gradient & missSBM \\
\cmidrule(lr){2-3}\cmidrule(lr){4-5}
& Dorm & Year & Dorm & Year & & & & & \\
\midrule
\multicolumn{10}{@{}l}{\itshape Caltech: five most probable missing edges}\\[2pt]
1 & -- & 2009 & 165 & 2007 & 1.000 & 0.281 & 0.007 & 0.684 & 0.000 \\
2 & -- & 2004 & -- & 2005 & 1.000 & 0.386 & 0.037 & 1.182 & 1.000 \\
3 & -- & 2005 & 171 & -- & 1.000 & 0.385 & 0.089 & 1.159 & 0.000 \\
4 & -- & 2004 & 169 & 2005 & 1.000 & 0.395 & 0.051 & 1.111 & 0.254 \\
5 & -- & 2004 & 166 & 2005 & 1.000 & 0.371 & 0.043 & 0.864 & 0.262 \\
\midrule
\multicolumn{10}{@{}l}{\itshape Caltech: five least probable missing edges}\\[2pt]
1 & -- & 2005 & 168 & 2008 & 0.000 & 0.084 & $-$0.052 & 0.180 & 0.000 \\
2 & -- & 2005 & 170 & 2008 & 0.000 & 0.091 & $-$0.029 & 0.204 & 0.000 \\
3 & -- & 2005 & 170 & 2006 & 0.000 & 0.104 & $-$0.039 & 0.027 & 0.000 \\
4 & -- & 2005 & 167 & 2006 & 0.000 & 0.077 & $-$0.119 & $-$0.098 & 0.000 \\
5 & -- & 2005 & 167 & 2008 & 0.000 & 0.063 & $-$0.114 & 0.078 & 0.000 \\
\midrule
\multicolumn{10}{@{}l}{\itshape Rice: five most probable missing edges}\\[2pt]
1 & -- & 2004 & 207 & 2008 & 1.000 & 0.165 & 0.028 & 0.530 & 0.000 \\
2 & -- & 2004 & 209 & 2008 & 1.000 & 0.188 & 0.044 & 0.644 & 0.000 \\
3 & -- & 2004 & 208 & 2008 & 1.000 & 0.467 & 0.243 & 1.013 & 0.000 \\
4 & -- & 2005 & 205 & --   & 1.000 & 0.264 & 0.083 & 1.000 & 0.000 \\
5 & 203 & --  & 207 & 2006 & 1.000 & 0.283 & 0.160 & 0.851 & 0.465 \\
\midrule
\multicolumn{10}{@{}l}{\itshape Rice: five least probable missing edges}\\[2pt]
1 & -- & 2005 & 207 & 2008 & 0.000 & 0.071 & $-$0.053 & 0.051 & 1.000 \\
2 & -- & 2005 & 210 & 2008 & 0.000 & 0.099 & 0.017 & 0.156 & 0.000 \\
3 & -- & 2005 & 203 & 2007 & 0.000 & 0.073 & $-$0.052 & 0.119 & 0.000 \\
4 & -- & 2005 & 203 & 2008 & 0.000 & 0.067 & $-$0.057 & 0.045 & 0.000 \\
5 & -- & 2005 & 202 & 2008 & 0.000 & 0.099 & 0.010 & 0.142 & 0.000 \\
\bottomrule
\end{tabular}
\end{table}

Since the true outcomes for missing entries are unavailable, the predictions in Table~\ref{tab:missing} cannot be evaluated directly against the induced network. Instead, we use the original Facebook friendship network as supplementary evidence. Among nodes with recorded dormitories and different graduation years, the empirical friendship rates for pairs sharing a dormitory are 0.29 at Caltech and 0.12 at Rice, compared with 0.04 and 0.01 for pairs in different dormitories. These comparisons use the 88\% of Caltech nodes and 95\% of Rice nodes with recorded dormitories.

At Caltech, rows~4 and~5 of Table~\ref{tab:missing} are among the highest-ranked groups. They pair year-2004 nodes with missing dormitory information with year-2005 nodes in dormitories 169 and 166, respectively. MLE assigns probability one to both groups. To examine these predictions more closely, consider node~39, a year-2004 node with unrecorded dormitory. It forms unobserved pairs with 17 year-2005 nodes in dormitory 169 and 12 in dormitory 166, all of which receive an MLE prediction of one.

However, the original Facebook network provides evidence favouring dormitory 169. Node~39 is friends with 10 of the 17 year-2005 nodes in dormitory 169, but none of the 12 in dormitory 166. Moreover, 51 of its 65 friends with recorded dormitories belong to dormitory 169. Since the graduation years differ, an edge in the induced network would require a shared dormitory. Thus, the pairs for node~39 involving dormitory 169 appear more plausible as missing edges than those involving dormitory 166, despite receiving identical MLE predictions. By comparison, missSBM assigns probabilities of approximately 0.25 to node~39's pairs in both groups.

Row~2 provides another example. It consists of pairs of year-2004 and year-2005 nodes for which both dormitory values are missing. All these entries are unobserved, and both MLE and missSBM assign probability one to every pair. However, their friendship patterns suggest membership in several different dormitories, indicating that only a small proportion of these pairs are likely to share a dormitory.

A similar pattern arises at Rice. Consider node~599, a year-2004 node with unrecorded dormitory. Of its 107 Facebook friends, 72 live in dormitory 203. In particular, it is friends with 37 of the 77 year-2008 nodes in dormitory 203, compared with only 3 of the 67 in dormitory 208 and none in the other seven year-2008 dormitories. Since the graduation years differ, an edge in the induced network requires the nodes to share a dormitory. Hence, at most one of the nine groups of year-2008 nodes, comprising 680 pairs in total, can consist of true edges.

Nevertheless, MLE assigns mean probabilities between 0.91 and 1.00 to all nine groups, despite the friendship evidence favouring dormitory 203. Conversely, missSBM assigns probability zero to the dormitory-203 group and probability one to dormitory 204, where node~599 has no recorded friends. These examples illustrate that strong community recovery and in-sample fit do not necessarily translate into reliable predictions for individual missing edges.

\section{Discussion}

In this work, we developed a likelihood-based spectral framework for logistic random dot product graphs, with particular emphasis on partially observed networks. Our starting point was the observation that, in networks with block structure, such as homogeneous stochastic block models, the leading eigenvector of the adjacency matrix primarily captures overall connectivity. Consequently, a linear RDPG without an intercept may not adequately represent the underlying community structure. The logistic RDPG addresses this limitation by introducing an intercept that controls overall network sparsity, while allowing latent dot products to capture structural variation. However, the nonlinear logistic link means that the resulting probability matrix is generally no longer low rank, limiting the direct applicability of conventional spectral embedding methods.

To address this challenge, we proposed centered adjacency spectral embedding, motivated by a scaled linear approximation to the latent dot products. Our bias--variance analysis establishes a fundamental limitation of this approach: while cASE can be consistent under shrinking latent signals, corresponding to weak community structure, its estimation error does not vanish under a fixed signal, even as the network grows. This persistent error motivates the use of cASE as an initialization rather than a final estimator, followed by likelihood-based refinement. We established a local Polyak--\L{}ojasiewicz inequality for the population objective in a neighbourhood of the true parameters, with an explicit radius characterizing the region of favourable optimization geometry, and derived conditions under which the cASE initializer lies within this region. We further extended the framework to partially observed networks by incorporating the realized observation mask into the likelihood. Under a restricted sampling condition, we established consistency of the masked maximum likelihood estimator.

Our numerical experiments support these theoretical findings and demonstrate the advantages of likelihood refinement, particularly when spectral estimates exhibit substantial bias or network observations are incomplete. The improvements are generally more valuable at lower observation rates and diminish as the network approaches full observation. One possible explanation is that spectral estimators which treat unobserved entries as non-edges may confound missingness with network sparsity, whereas the masked likelihood explicitly distinguishes unobserved entries from observed non-edges. For example, in the graphon experiment, the difference in mean squared error between cASE and MLE is largest at an observation probability of $\alpha=0.1$ and vanishes as $\alpha\to1$ (Figure~\ref{fig:graphon}). The real-data applications also demonstrate improvements over cASE, particularly in link prediction and community recovery (Tables~\ref{tab:london_results} and~\ref{tab:facebook_ari}). The simulations further illustrate the bias--variance analysis: under fixed latent signals, likelihood refinement reduces the persistent estimation error identified in Corollary~\ref{cor:case-fixed-floor}, whereas under shrinking signals the performance gap narrows, consistent with Corollary~\ref{cor:case-shrinking}.

The effectiveness of cASE also depends on the spectral structure of the network. In particular, double-centering is most beneficial when the leading eigenvector of the adjacency matrix is approximately constant, so that it predominantly represents overall connectivity. When this condition is not satisfied, double centering may leave a non-negligible residual component associated with the leading eigenvalue, potentially distorting the estimated latent structure and affecting dimension selection. This highlights an important practical limitation of spectral initialization and further motivates likelihood-based refinement.

Several directions for future research emerge from this work. First, extending the framework to generalized random dot product graphs \citep{grdpg} would allow indefinite latent inner products and accommodate a broader range of network structures. Second, the current parametrization does not explicitly account for degree heterogeneity. Introducing node-specific intercepts through
\[
\Theta_{ij}=\rho+a_i+a_j+x_i^\top x_j
\]
would provide a more flexible model, although it would also require additional identifiability constraints and modifications to the estimation procedure. In this setting, spectral initialization could draw on normalized-adjacency methods developed for degree-corrected block models \citep{ali2018improved,hong2026network}. Third, incorporating observed dyadic covariates directly into the linear predictor through an additional term $z_{ij}^\top\beta$ would allow the separation of observed covariate effects from latent network structure.

Another important extension concerns the observation mechanism. Our current theory assumes a known observation mask with a homogeneous sampling rate, whereas many applications involve heterogeneous or structurally dependent missingness. Accommodating such mechanisms would require suitable extensions of the restricted sampling condition and the associated consistency analysis.

Finally, several theoretical questions remain open. Our results provide matrix-level estimation guarantees, but extending these to individual latent positions would yield a more detailed understanding of recovery accuracy. Moreover, the current analysis treats spectral initialization, the local geometry of the population likelihood, and the global minimizer of the masked likelihood separately. Establishing corresponding guarantees for the empirical optimization algorithm, including the existence of an appropriate likelihood solution and convergence of the algorithm initialized at cASE under partial observation, would provide a more complete theoretical justification for the proposed procedure.

\bibliographystyle{plainnat}
\bibliography{references}

\appendix

\section{Proof of lemmas}

\begin{lemma}\label{lem:curvature}
For every $T\in\mathcal D_B^{\rho^*}$ and every symmetric $K$,
\begin{align}
\frac{\epsilon_B}{2}\,\|K\|_{F,\mathrm{off}}^2\;\le\;[\nabla^2f(T)](K,K)\;\le\;\frac18\,\|K\|_{F,\mathrm{off}}^2 .
\end{align}
\end{lemma}
\begin{proof}
On $\mathcal D_B^{\rho^*}$ we have $\epsilon_B\le\sigma'(T_{ij}+\rho^*)\le\tfrac14$, and by symmetry $\sum_{i<j}K_{ij}^2=\tfrac12\|K\|_{F,\mathrm{off}}^2$. Apply \eqref{eq:hessian-f}.
\end{proof}

\begin{lemma}\label{lem:Z-op}
Let $\mathcal E:=M\circ(\tilde A-\sigma(\Theta^*))$, where $\Theta^*=\rho^*\mathbf 1\mathbf 1^\top+T^*$. There is an absolute constant $C>0$ such that, for any $\eta\in(0,1)$, with probability at least $1-\eta$,
\begin{align}
\|\mathcal E\|_{\mathrm{op}}\le C\Bigg(\sqrt{n\alpha\log\Big(\frac{2n}{\eta}\Big)}+\log\Big(\frac{2n}{\eta}\Big)\Bigg).
\end{align}
In particular, if $n\alpha\gtrsim\log(2n/\eta)$, then, with probability at least $1-\eta$,
\begin{align}
\|\mathcal E\|_{\mathrm{op}}\le C\sqrt{n\alpha\log\Big(\frac{2n}{\eta}\Big)}.
\end{align}
\end{lemma}

\begin{proof}
Since $M$ is binary, $\mathcal E=M\circ(A-\sigma(\Theta^*))$. For $i<j$ define
\begin{align}
\mathcal E_{ij}:=M_{ij}\big(A_{ij}-\sigma(\Theta^*_{ij})\big),\qquad W^{(i,j)}:=\mathcal E_{ij}\,(e_ie_j^\top+e_je_i^\top),
\end{align}
so that $\mathcal E=\sum_{i<j}W^{(i,j)}$. The matrices $W^{(i,j)}$ are independent, symmetric and mean zero, because $M_{ij}$ is independent of $A_{ij}$. Moreover $\|W^{(i,j)}\|_{\mathrm{op}}=|\mathcal E_{ij}|\le1$ almost surely.

Since $(e_ie_j^\top+e_je_i^\top)^2=e_ie_i^\top+e_je_j^\top$,
\begin{align}
\sum_{i<j}\mathbb E\big[(W^{(i,j)})^2\big]=\sum_{i<j}\mathbb E[\mathcal E_{ij}^2]\,(e_ie_i^\top+e_je_j^\top),
\end{align}
which is diagonal with $k$-th entry $\sum_{j\ne k}\mathbb E[\mathcal E_{kj}^2]$. By independence of $M_{ij}$ and $A_{ij}$,
\begin{align}
\mathbb E[\mathcal E_{ij}^2]=\mathbb E[M_{ij}^2]\,\mathbb E\big[(A_{ij}-\sigma(\Theta^*_{ij}))^2\big]=\alpha\,\sigma(\Theta^*_{ij})\big(1-\sigma(\Theta^*_{ij})\big)\le\frac\alpha4,
\end{align}
and therefore
\begin{align}
\Big\|\sum_{i<j}\mathbb E\big[(W^{(i,j)})^2\big]\Big\|_{\mathrm{op}}=\max_k\sum_{j\ne k}\mathbb E[\mathcal E_{kj}^2]\le\frac{n\alpha}{4}.
\end{align}
Matrix Bernstein with $L=1$ and $\nu^2\le n\alpha/4$ gives, for all $t\ge0$,
\begin{align}
\Pr\big(\|\mathcal E\|_{\mathrm{op}}\ge t\big)\le2n\exp\Big(-\frac{t^2/2}{n\alpha/4+t/3}\Big).
\end{align}
Solving for $t$ with $1-\eta$ gives the first claim. If $n\alpha\gtrsim\log(2n/\eta)$, then $\log(2n/\eta)\lesssim\sqrt{n\alpha\log(2n/\eta)}$, so the second term is dominated and the second claim follows.
\end{proof}

\begin{lemma}\label{lem:bhoj}
    Let $X, Z \in \mathbb{R}^{n \times d}$ be two arbitrary matrices such that 
    $Z^\top X = X^\top Z$ is positive semidefinite. Then
\begin{align}
    \lambda_d(ZZ^\top)\,\|Z - X\|_F^2
    \;\le\; \frac{1}{2(\sqrt{2} - 1)}\,\|ZZ^\top - XX^\top\|_F^2.
\end{align}
Here $\lambda_d(ZZ^\top)$ denotes the $d$-th largest eigenvalue of $ZZ^\top$.
\end{lemma}

\begin{proof}
    Refer (\cite{bhojanapalli2016global}) for proof
\end{proof}

\begin{lemma}\label{lem:off-full}
Let $T^*=X^*X^{*\top}$ have rank $d$, and let $X,X^*\in\mathcal C_B$, where $\max_i\|x_i\|_2^2\le B$. Let $O\in\mathbb O(d)$ minimize $\|X-X^*O\|_F$, and define
\begin{align*}
Z:=X^*O,\qquad E:=X-Z,\qquad \Delta:=XX^\top-T^*.
\end{align*}
Suppose
\begin{align*}
c_{\mathrm{off}}:=1-\frac{2B}{(\sqrt2-1)\lambda_d(T^*)}>0,
\end{align*}
and define $\bar\epsilon_B:=\tfrac12\epsilon_Bc_{\mathrm{off}}$ and $r_{\mathrm{PL}}:=4(\sqrt2-1)\,\bar\epsilon_B\,\lambda_d(T^*)$. Then
\begin{align}
\|\Delta\|_{F,\mathrm{off}}^2\ge c_{\mathrm{off}}\|\Delta\|_F^2.
\end{align}
\end{lemma}

\begin{proof}
Let $\psi_i$ and $z_i$ be the $i$-th rows of $E$ and $Z$. Since $Z=X^*O$ and $O$ is orthogonal, $\|z_i\|_2=\|x_i^*\|_2\le\sqrt B$, and $\|x_i\|_2\le\sqrt B$ because $X\in\mathcal C_B$. Moreover,
\begin{align*}
\Delta_{ii}=\|x_i\|_2^2-\|z_i\|_2^2=\psi_i^\top(x_i+z_i),\qquad\text{so}\qquad \Delta_{ii}^2\le4B\|\psi_i\|_2^2 .
\end{align*}
Summing over $i$ and using Lemma~\ref{lem:bhoj}, which applies because of the positive definite assumption $Z^\top X=X^\top Z\succeq0$ and $ZZ^\top=T^*$ (so that $\|E\|_F^2\le\|\Delta\|_F^2/\{2(\sqrt2-1)\lambda_d(T^*)\}$),
\begin{align*}
\sum_i\Delta_{ii}^2\le4B\|E\|_F^2\le\frac{2B}{(\sqrt2-1)\lambda_d(T^*)}\|\Delta\|_F^2 .
\end{align*}
Therefore
\begin{align*}
\|\Delta\|_{F,\mathrm{off}}^2=\|\Delta\|_F^2-\sum_i\Delta_{ii}^2\ge c_{\mathrm{off}}\|\Delta\|_F^2 .
\end{align*}
\end{proof}

\begin{lemma}\label{lem:quad-growth}
Let $T^*=X^*X^{*\top}$ have rank $d$, with $X^*\in\mathcal C_B$, $\nabla f(T^*)=0$ and $\lambda_d(T^*)>2B/(\sqrt2-1)$, and let $\bar\epsilon_B=\tfrac12\epsilon_Bc_{\mathrm{off}}$ with $c_{\mathrm{off}}$ as in Lemma~\ref{lem:off-full}. Fix $X\in\mathcal C_B$, set $T:=XX^\top$ and $\Delta:=T-T^*$, and suppose $T^*+t\Delta\in\mathcal D_B^{\rho^*}$ for all $t\in[0,1]$. Then
\begin{align}
\frac{\bar\epsilon_B}{2}\|\Delta\|_F^2\ \le\ f(T)-f(T^*)\ \le\ \frac18\|\Delta\|_F^2.
\end{align}
\end{lemma}

\begin{proof}
Since $\nabla f(T^*)=0$, Taylor's theorem gives
\begin{align}
f(T)-f(T^*)=\int_0^1(1-s)\,[\nabla^2f(T^*+s\Delta)](\Delta,\Delta)\,ds.
\end{align}
By Lemma~\ref{lem:curvature} and Lemma~\ref{lem:off-full}, for every $s\in[0,1]$,
\begin{align}
\bar\epsilon_B\|\Delta\|_F^2\le\frac{\epsilon_B}{2}\|\Delta\|_{F,\mathrm{off}}^2\le[\nabla^2f(T^*+s\Delta)](\Delta,\Delta)\le\frac14\|\Delta\|_F^2.
\end{align}
Integrating and using $\int_0^1(1-s)\,ds=\tfrac12$ proves the claim.
\end{proof}

\begin{lemma}\label{lem:grad-bound}
Let $T^*=X^*X^{*\top}$ have rank $d$, with $X^*\in\mathcal C_B$ and $\nabla f(T^*)=0$. Consider $g(X):=f(XX^\top)$. For $X\in\mathcal C_B$, let $O\in\mathbb O(d)$ minimize $\|X-X^*O\|_F$, and set
\[
E:=X-X^*O,\qquad \Delta:=XX^\top-T^*.
\]
If $T^*+s\Delta\in\mathcal D_B^{\rho^*}$ for all $s\in[0,1]$, then, for $E\ne0$,
\begin{align}
    \|\nabla g(X)\|_F \ge \bar\epsilon_B\frac{\|\Delta\|_F^2}{\|E\|_F} -\frac14\|\Delta\|_F\|E\|_F.
    \label{eq:concl-g6-raw}
\end{align}
\end{lemma}

\begin{proof}\label{app:grad-bound}
Let $Z:=X^*O$. Since $X=Z+E$ and $ZZ^\top=T^*$,
\begin{align}
    \Delta=XX^\top-ZZ^\top=ZE^\top+EZ^\top+EE^\top.
    \tag{G1}
\end{align}
Since $\nabla f(T)$ is symmetric and $\nabla g(X)=2\nabla f(T)X$,
\begin{align}
    \langle\nabla g(X),E\rangle =2\langle\nabla f(T),ZE^\top+EE^\top\rangle.
\end{align}
Moreover,
\begin{align}
    2\langle\nabla f(T),ZE^\top\rangle =\langle\nabla f(T),ZE^\top+EZ^\top\rangle =\langle\nabla f(T),\Delta\rangle -\langle\nabla f(T),EE^\top\rangle.
\end{align}
Therefore,
\begin{align}
    \langle\nabla g(X),E\rangle = \langle\nabla f(T),\Delta\rangle + \langle\nabla f(T),EE^\top\rangle.
    \tag{G2}
\end{align}
Along $T_s:=T^*+s\Delta$, the fundamental theorem of calculus gives
\begin{align}
    \langle\nabla f(T),\Delta\rangle = \int_0^1[\nabla^2f(T_s)](\Delta,\Delta)\,ds \ge \frac{\epsilon_B}{2}\|\Delta\|_{F,\mathrm{off}}^2 \ge \bar\epsilon\|\Delta\|_F^2,
    \tag{G3}
\end{align}
where the last inequality follows from Lemma~\ref{lem:off-full}.

By the upper bound in Lemma~\ref{lem:off-full},
\begin{align}
    \big|[\nabla^2f(T_s)](\Delta,EE^\top)\big| \le \frac14\|\Delta\|_F\|EE^\top\|_F \le \frac14\|\Delta\|_F\|E\|_F^2.
\end{align}
Integrating over $s\in[0,1]$ gives
\begin{align}
    \big|\langle\nabla f(T),EE^\top\rangle\big| \le \frac14\|\Delta\|_F\|E\|_F^2.
    \tag{G4}
\end{align}
By Cauchy--Schwarz, combining (G2)--(G4) yields
\begin{align}
    \|\nabla g(X)\|_F\|E\|_F \ge \bar\epsilon_B\|\Delta\|_F^2 -\frac14\|\Delta\|_F\|E\|_F^2.
\end{align}
Dividing by $\|E\|_F$ proves \eqref{eq:concl-g6-raw}.
\end{proof}

\begin{lemma}
\label{lipschitz}
For every fixed $\rho\in\mathbb R$ and every $X,Y\in\mathcal C_B$,
\begin{align}
\|\nabla_X\ell(X,\rho)-\nabla_X\ell(Y,\rho)\|_F \le \left(\frac{nB}{2}+n\right)\|X-Y\|_F \le n(B+2)\|X-Y\|_F.
\end{align}
\end{lemma}

\begin{proof}
With $\Theta_X:=XX^\top+\rho\mathbf1\mathbf1^\top$, $E_X:=M\circ\{\sigma(\Theta_X)-\tilde A\}$ (and $\Theta_Y,E_Y$ analogously),
\begin{align}
\nabla_X\ell(X,\rho)-\nabla_X\ell(Y,\rho) = (E_X-E_Y)X+E_Y(X-Y).
\end{align}
Since $\sup_u\sigma'(u)=1/4$, masking cannot increase the Frobenius norm, and $\Theta_X-\Theta_Y=XX^\top-YY^\top$,
\begin{align}
\|E_X-E_Y\|_F \le \frac14\|XX^\top-YY^\top\|_F \le \frac14\bigl(\|X\|_{\mathrm{op}}+\|Y\|_{\mathrm{op}}\bigr)\|X-Y\|_F \le \frac12\sqrt{nB}\,\|X-Y\|_F,
\end{align}
using $\|X\|_{\mathrm{op}}\le\|X\|_F\le\sqrt{nB}$ (likewise $Y$), so $\|(E_X-E_Y)X\|_F\le\frac{nB}{2}\|X-Y\|_F$. Every entry of $E_Y$ has absolute value at most one, so $\|E_Y\|_{\mathrm{op}}\le\|E_Y\|_F\le\sqrt{n(n-1)}\le n$, giving $\|E_Y(X-Y)\|_F\le n\|X-Y\|_F$. Combining both bounds,
\begin{align}
\|\nabla_X\ell(X,\rho)-\nabla_X\ell(Y,\rho)\|_F \le \left(\frac{nB}{2}+n\right)\|X-Y\|_F \le n(B+2)\|X-Y\|_F.
\end{align}
\end{proof}

\section{Proof of theorems}

\subsection{Proof of Theorem~\ref{thm:case-bias-variance}}\label{app:bias-var}

\begin{proof}:
We linearize $P^*$ around $\rho^*$: $P^* \approx \sigma(\rho^*) + \sigma'(\rho^*)T^* + R$. Double-centering $P^*$ removes the constant term, so
\begin{align}
HP^*H = \sigma'(\rho^*)T^* + HRH.
\end{align}
Define $\hat S = HAH$, so that $\hat T_0 = \sigma'(\rho^*)^{-1}[\hat S]_{d,+}$. Since $A = P^*-D+\mathcal E$ with $\mathcal E = A-(P^*-D)$ and $\mathbb E[\mathcal E]=0$,
\begin{align}
\hat S &= HP^*H - HDH + H\mathcal EH \nonumber\\
&= \sigma'(\rho^*)T^* + H(R-D)H + H\mathcal EH.
\end{align}
This decomposition separates the linear signal, the linearization bias, and the sampling noise. Since $[\hat S]_{d,+}$ truncates $\hat S$ at rank $d$ and the bias term need not itself be rank $d$, we write the eigendecomposition $T^*=U^*\Lambda U^{*\top}$ and let $P_0=U^*U^{*\top}$ project onto the rank-$d$ eigenspace. Because $T^*$ is centered, $HU^*=U^*$ and $HP_0=P_0H=P_0$.

Let $Z = H(R-D)H+H\mathcal EH$, so $\hat S = \sigma'(\rho^*)T^*+Z$. Applying the first-order rank-$d$ projection expansion of Corollary 2 of \cite{vu2021perturbation} for the symmetric case,
\begin{align}
[\hat S]_{d,+} = \sigma'(\rho^*)T^* + ZP_0+P_0Z-P_0ZP_0+\tilde Q = \sigma'(\rho^*)T^* + \mathcal L(Z) + \tilde Q.
\end{align}
Dividing by $\sigma'(\rho^*)$ and using $HP_0=P_0H=P_0$,
\begin{align}
\hat T_0 - T^* = \frac{\mathcal L(R-D)}{\sigma'(\rho^*)} + \frac{\mathcal L(\mathcal E)}{\sigma'(\rho^*)} + \frac{\tilde Q}{\sigma'(\rho^*)}. \label{eq:pf-decomp}
\end{align}
Taking expectations in \eqref{eq:pf-decomp},
\begin{align}
\mathrm{Bias}(\hat T_0) = \frac{\mathcal L(R-D)}{\sigma'(\rho^*)} + \frac{\mathbb E[\tilde Q]}{\sigma'(\rho^*)}.
\end{align}
Expand $R$ via its Taylor series at $\rho^*$: $R_{ij} = \tfrac12\sigma''(\rho^*)T^{*2}_{ij} + R_{3,ij}$, with $R_3$ the third-order remainder. Substituting,
\begin{align}
\mathrm{Bias}(\hat T_0) &= \frac{\sigma''(\rho^*)}{2\sigma'(\rho^*)}\,\mathcal L\!\big((T^*)^{\circ 2}\big) + \frac{\mathcal L(R_3-D)}{\sigma'(\rho^*)} + \frac{\mathbb E[\tilde Q]}{\sigma'(\rho^*)} = B_2 + C + \frac{\mathbb E[\tilde Q]}{\sigma'(\rho^*)},
\end{align}
where $B_2 = \frac{\sigma''(\rho^*)}{2\sigma'(\rho^*)}\mathcal L((T^*)^{\circ2})$ and $C=\sigma'(\rho^*)^{-1}\mathcal L(R_3-D)$.

\medskip\noindent\textit{Bounding $\|C\|_F$.} By the triangle inequality,
\begin{align}
\|C\|_F \le \frac{1}{\sigma'(\rho^*)}\|HR_3P_0+P_0R_3H-P_0R_3P_0\|_F + \frac{1}{\sigma'(\rho^*)}\|HDP_0+P_0DH-P_0DP_0\|_F.
\end{align}
For the logistic link, $(\log\sigma'(u))' = 1-2\sigma(u)$ and $\sigma'''(u)=\sigma'(u)(1-6\sigma(u)+6\sigma(u)^2)$, both bounded by one in magnitude. Hence whenever $|u-\rho^*|\le\tau$, $\sigma'(u)\le\sigma'(\rho^*)e^\tau$ and $\sigma'''(u)\le\sigma'(u)e^\tau$. Taylor's theorem then gives $\|R_3\|_F \le \tfrac{\sigma'(\rho^*)e^\tau}{6}\|T^{*\circ3}\|_F$. Writing $H=P_0+(H-P_0)$,
\begin{align}
HR_3P_0+P_0R_3H-P_0R_3P_0 = P_0R_3P_0+(H-P_0)R_3P_0+P_0R_3(H-P_0),
\end{align}
and these three terms are exactly the components of $HR_3H$, so $\|\mathcal L(R_3)\|_F\le\|HR_3H\|_F\le\|R_3\|_F$, giving
\begin{align}
\frac{1}{\sigma'(\rho^*)}\|\mathcal L(R_3)\|_F \le \frac{e^\tau}{6}\|(T^*)^{\circ3}\|_F.
\end{align}
For the diagonal term, similarly $HDP_0+P_0DH-P_0DP_0 = P_0DP_0+(H-P_0)DP_0+P_0D(H-P_0)$, and since $D$ is symmetric the last two blocks have equal Frobenius norm:
\begin{align}
\|\mathcal L(D)\|_F^2 &= \|P_0DP_0\|_F^2 + 2\|(H-P_0)DP_0\|_F^2 \le 2\big(\|P_0DP_0\|_F^2+\|(H-P_0)DP_0\|_F^2\big) \nonumber\\
&= 2\|HDP_0\|_F^2 \le \|DP_0\|_F^2 \le 2d\|D\|_{\mathrm{op}}.
\end{align}
Hence $\|\mathcal L(D)\|_F \le \sqrt{2d}\,\|D\|_{\mathrm{op}}$, and combining,
\begin{align}
\|C\|_F \le \frac{e^\tau}{6}\|(T^*)^{\circ3}\|_F + \frac{\sqrt{2d}\,\|D\|_{\mathrm{op}}}{\sigma'(\rho^*)}. \label{eq:pf-Cbound}
\end{align}

\medskip\noindent\textit{Bounding $\mathbb E[\tilde Q]$.} Let $\lambda_d(T^*)$ be the smallest nonzero eigenvalue of $T^*$ and $g=\sigma'(\rho^*)\lambda_d(T^*)$ the unperturbed smallest eigenvalue of $\sigma'(\rho^*)T^*$. Since $[\hat S]_{d,+}$ is the rank-$d$ truncation of $\hat S$, $\lambda_{d+1}(\hat S)\le\epsilon$ and $\lambda_n(\hat S)\ge-\epsilon$ for $\epsilon=\|Z\|_{\mathrm{op}}$, so $\|\hat S-[\hat S]_{d,+}\|_{\mathrm{op}}\le\epsilon$ and
\begin{align}
\|[\hat S]_{d,+}-\sigma'(\rho^*)T^*\|_{\mathrm{op}} \le \|[\hat S]_{d,+}-\hat S\|_{\mathrm{op}}+\|Z\|_{\mathrm{op}} \le 2\epsilon.
\end{align}
Also $\mathcal L(Z) = Z - (I-P_0)Z(I-P_0)$, so $\|\mathcal L(Z)\|_{\mathrm{op}}\le2\epsilon$, and therefore
\begin{align}
\|\tilde Q\|_{\mathrm{op}} \le \|[\hat S]_{d,+}-\sigma'(\rho^*)T^*\|_{\mathrm{op}} + \|\mathcal L(Z)\|_{\mathrm{op}} \le 4\epsilon. \label{eq:pf-Q-trivial}
\end{align}
If $\epsilon\ge g/2$ then $2\epsilon/g\ge1$, so $4\epsilon \le 4\epsilon(2\epsilon/g) = 8\epsilon^2/g$. Suppose instead $\epsilon<g/2$. By Weyl's inequality, $\lambda_d(\hat S) = g-\epsilon>g/2>0$. Let $\hat S\hat U=\hat U\hat\Lambda$ with $\hat U$ orthonormal, $\hat P=\hat U\hat U^\top$, $\hat P^\perp=I-\hat P$, $P_0^\perp=I-P_0$. Since the retained eigenvalues are positive, $[\hat S]_{d,+}=\hat S\hat P$. Multiplying by $P_0^\perp$,
\begin{align}
P_0^\perp\hat S\hat U = P_0^\perp\hat U\hat\Lambda \implies P_0^\perp Z\hat U = P_0^\perp\hat U\hat\Lambda \implies P_0^\perp\hat U = P_0^\perp Z\hat U\hat\Lambda^{-1}.
\end{align}
Hence $\|P_0^\perp\hat U\|_{\mathrm{op}} = \epsilon/\lambda_d(\hat S) = \epsilon/(g-\epsilon)$. Let $\eta=\|P_0^\perp\hat P\|_{\mathrm{op}}=\|\hat PP_0^\perp\|_{\mathrm{op}}=\|P_0^\perp\hat U\|_{\mathrm{op}}$, so $\eta\le\epsilon/(g-\epsilon)\in(0,1)$.

Let $\hat W=\hat S-[\hat S]_{d,+}=\hat P^\perp\hat S\hat P^\perp$, so $\|\hat W\|_{\mathrm{op}}\le\epsilon$ by the earlier Weyl argument. Using $ZP_0+P_0Z-P_0ZP_0=Z-P_0^\perp ZP_0^\perp$,
\begin{align}
\tilde Q = [\hat S]_{d,+}-\sigma'(\rho^*)T^*-Z+P_0^\perp ZP_0^\perp = [\hat S]_{d,+}-\hat S+P_0^\perp ZP_0^\perp = P_0^\perp ZP_0^\perp - \hat W.
\end{align}
Insert $I=P_0+P_0^\perp$ on both sides: $\tilde Q = P_0\tilde QP_0+P_0\tilde QP_0^\perp+P_0^\perp\tilde QP_0+P_0^\perp\tilde QP_0^\perp$. For the first block, $P_0\tilde QP_0=P_0[P_0^\perp ZP_0^\perp-\hat W]P_0=-P_0\hat WP_0$, and since $\hat W=\hat P^\perp\hat W\hat P^\perp$,
\begin{align}
P_0\tilde QP_0 = -[P_0\hat P^\perp]\hat W[\hat P^\perp P_0] \implies \|P_0\tilde QP_0\|_{\mathrm{op}} = \epsilon\eta^2.
\end{align}
For the off-diagonal blocks, $P_0\tilde QP_0^\perp=-P_0\hat WP_0^\perp=-[P_0\hat P^\perp]\hat W[\hat P^\perp P_0^\perp]$, giving $\|P_0\tilde QP_0^\perp\|_{\mathrm{op}}=\|P_0^\perp\tilde QP_0\|_{\mathrm{op}}\le\epsilon\eta$. For the last block, using $\tilde Q=P_0^\perp ZP_0^\perp-\hat W$ and $\hat W=\hat S-[\hat S]_{d,+}$,
\begin{align}
P_0^\perp\tilde QP_0^\perp = P_0^\perp ZP_0^\perp - P_0^\perp\hat SP_0^\perp + P_0^\perp[\hat S]_{d,+}P_0^\perp = P_0^\perp[\hat S]_{d,+}P_0^\perp = P_0^\perp Z\hat PP_0^\perp,
\end{align}
so $\|P_0^\perp\tilde QP_0^\perp\|_{\mathrm{op}} \le \|Z\|_{\mathrm{op}}\|\hat PP_0^\perp\|_{\mathrm{op}} \le \epsilon\eta$. Combining all four blocks,
\begin{align}
\|\tilde Q\|_{\mathrm{op}} \le \epsilon\eta^2+\epsilon\eta+\epsilon\eta+\epsilon\eta \le 4\epsilon\eta \le \frac{4\epsilon^2}{g-\epsilon} \le \frac{8\epsilon^2}{g}. \label{eq:pf-Q-tight}
\end{align}
Together \eqref{eq:pf-Q-trivial}--\eqref{eq:pf-Q-tight} give $\|\tilde Q\|_{\mathrm{op}}\le8\epsilon^2/g$ in both cases. Since $\tilde Q$ has rank at most $3d$, $\|\tilde Q\|_F=\sqrt{3d}\|\tilde Q\|_{\mathrm{op}}$, so
\begin{align}
\|\tilde Q\|_F \le \frac{8\sqrt{3d}\,\|Z\|_{\mathrm{op}}^2}{\sigma'(\rho^*)\lambda_d(T^*)}, \qquad \frac{\|\mathbb E\tilde Q\|_F}{\sigma'(\rho^*)} \le \frac{8\sqrt{3d}\,\mathbb E\|Z\|_{\mathrm{op}}^2}{\sigma'(\rho^*)^2\lambda_d(T^*)}. \label{eq:pf-Qbound}
\end{align}

\medskip\noindent\textit{Bounding $\mathbb E\|Z\|_{\mathrm{op}}^2$.} Write $\delta=\|H(R-D)H\|_{\mathrm{op}}$, fixed given $T^*,\rho^*$. Since $H$ is an orthogonal projection, $\|Z\|_{\mathrm{op}}\le\delta+\|\mathcal E\|_{\mathrm{op}}$, and by Minkowski's inequality $(\mathbb E\|Z\|_{\mathrm{op}}^2)^{1/2}\le\delta+(\mathbb E\|\mathcal E\|_{\mathrm{op}}^2)^{1/2}$. The cASE estimator is defined on the fully observed network, i.e.\ $M\equiv1$ ($\alpha=1$) in the notation of Lemma~\ref{lem:Z-op}, so for every $\eta\in(0,1)$, with probability at least $1-\eta$,
\begin{align}
\|\mathcal E\|_{\mathrm{op}} \le C\Big(\sqrt{n\log(2n/\eta)} + \log(2n/\eta)\Big).
\end{align}
Setting $\eta=e^{-s}$ and integrating the tail exactly as in the proof of Lemma~\ref{lem:Z-op}, $\mathbb E\|\mathcal E\|_{\mathrm{op}}^2 = \int_0^\infty 2t\Pr(\|\mathcal E\|_{\mathrm{op}}>t)\,dt$, gives
\begin{align}
(\mathbb E\|\mathcal E\|_{\mathrm{op}}^2)^{1/2} \le C'\big(\sqrt{n\log(2n)} + \log(2n)\big)
\end{align}
for an absolute constant $C'$, and therefore
\begin{align}
(\mathbb E\|Z\|_{\mathrm{op}}^2)^{1/2} \le \|H(R-D)H\|_{\mathrm{op}} + C'\big(\sqrt{n\log(2n)} + \log(2n)\big). \label{eq:pf-Zbound}
\end{align}
Substituting \eqref{eq:pf-Zbound} into \eqref{eq:pf-Qbound} and combining with \eqref{eq:pf-Cbound} leads to the stated bias bound.

\medskip\noindent\textit{Variance:} With $N:=\mathcal L(\mathcal E)/\sigma'(\rho^*)$. By \eqref{eq:pf-decomp}, $\hat T_0-\mathbb E\hat T_0=N+(\tilde Q-\mathbb E\tilde Q)/\sigma'(\rho^*)$ and $\mathbb E N=0$, so
\begin{align}
\mathbb E\|\hat T_0-T^*\|_F^2=\|\mathrm{Bias}\|_F^2+\mathbb E\|N\|_F^2+\frac{2}{\sigma'(\rho^*)^2}\,\mathbb E\langle\mathcal L(\mathcal E),\tilde Q\rangle_F+\frac{\mathbb E\|\tilde Q\|_F^2-\|\mathbb E\tilde Q\|_F^2}{\sigma'(\rho^*)^2}.
\end{align}
Since $\mathcal E=\sum_{k<l}(A_{kl}-P^*_{kl})F^{kl}$ is a sum of independent mean-zero terms with variances $P^*_{kl}(1-P^*_{kl})$ and $\mathcal L$ is linear, $\mathbb E\|N\|_F^2=\sigma'(\rho^*)^{-2}\sum_{k<l}P^*_{kl}(1-P^*_{kl})\|\mathcal L(F^{kl})\|_F^2$. Dividing by $n^2$ and using $\mathrm{Bias}=B_2+C+\mathbb E[\tilde Q]/\sigma'(\rho^*)$ gives \eqref{eq:case-mse-exact}.
\end{proof}

\subsection{Proof of Theorem \ref{thm:local-pl-radius}}
\begin{proof}:\label{app:local-pl-radius}
Let $T:=XX^\top$ and $\Delta:=T-T^*$. By Lemma~\ref{lem:quad-growth},
\begin{align}
\frac{\bar\epsilon_B}{2}\|\Delta\|_F^2 \le f(T)-f(T^*) \le \frac18\|\Delta\|_F^2.
\label{eq:qg-bounds-proof2}
\end{align}

Let $O\in\mathbb O(d)$ minimize $\|X-X^*O\|_F$, and set $Z:=X^*O$ and $E:=X-Z$. The optimal Procrustes alignment satisfies $Z^\top X=X^\top Z\succeq0$, while $ZZ^\top=T^*$ and $\Delta=XX^\top-ZZ^\top$.

By Lemma~\ref{lem:grad-bound},
\begin{align}
\|\nabla g(X)\|_F \ge \bar\epsilon_B\frac{\|\Delta\|_F^2}{\|E\|_F} -\frac14\|\Delta\|_F\|E\|_F, \qquad E\ne0.
\label{eq:post-division2}
\end{align}
The claim is trivial if $E=0$, since then $\Delta=0$.

Since $Z^\top X=X^\top Z\succeq0$, Lemma~\ref{lem:bhoj} applied to $(X,Z)$ gives
\begin{align}
\|E\|_F \le \frac{\|\Delta\|_F}{\kappa}, \qquad \kappa:=\sqrt{2(\sqrt2-1)\lambda_d(T^*)}.
\label{eq:E-from-Delta-proof2}
\end{align}
The right-hand side of \eqref{eq:post-division2} is decreasing in $\|E\|_F$, so \eqref{eq:E-from-Delta-proof2} gives
\begin{align}
\|\nabla g(X)\|_F \ge \|\Delta\|_F \left[ \bar\epsilon_B\kappa-\frac{\|\Delta\|_F}{4\kappa} \right].
\label{eq:bracket-proof2}
\end{align}
The bracket is at least $\tfrac12\bar\epsilon_B\kappa$ whenever
\begin{align}
\|\Delta\|_F\le r_{\mathrm{PL}}=2\bar\epsilon_B\kappa^2=4(\sqrt2-1)\bar\epsilon_B\lambda_d(T^*)\label{eq:radius-cond-proof2}
\end{align}
Hence,
\begin{align}
\|\nabla g(X)\|_F \ge \frac{\bar\epsilon_B}{2} \sqrt{2(\sqrt2-1)\lambda_d(T^*)}\, \|\Delta\|_F.
\label{eq:gradg-lower-proof2}
\end{align}

By Weyl's inequality,
\begin{align*}
\sigma_{\min}(X) \ge \sigma_{\min}(Z)-\|X-Z\|_{\mathrm{op}} \ge \sqrt{\lambda_d(T^*)}-\|E\|_F.
\end{align*}
On the ball \eqref{eq:radius-cond-proof2}, \eqref{eq:E-from-Delta-proof2} gives $\|E\|_F\le r_{\rm{PL}}/\kappa$. Since $\bar\epsilon_B\le \frac{\bar\epsilon_B}{2}\le\tfrac18$ and $\sqrt2-1<\tfrac12$,
\begin{align}
(r_{\rm{PL}}/\kappa)^2 = 8\bar\epsilon_B^2(\sqrt2-1)\lambda_d(T^*) \le \frac{\lambda_d(T^*)}{4}.
\end{align}
Therefore,
\begin{align*}
\|E\|_F \le \frac12\sqrt{\lambda_d(T^*)},
\end{align*}
and consequently
\begin{align*}
\sigma_{\min}(X) \ge \frac12\sqrt{\lambda_d(T^*)}.
\end{align*}

Squaring \eqref{eq:gradg-lower-proof2} and multiplying by $\tfrac12$ gives
\begin{align}
\frac12\|\nabla g(X)\|_F^2 \ge \frac{\bar\epsilon_B^2(\sqrt2-1)}{4} \lambda_d(T^*)\|\Delta\|_F^2.
\end{align}
Using the upper bound in \eqref{eq:qg-bounds-proof2}, $\|\Delta\|_F^2\ge8\{f(T)-f(T^*)\}$, we obtain
\begin{align}
\frac12\|\nabla g(X)\|_F^2 \ge 2(\sqrt2-1)\bar\epsilon_B^2\lambda_d(T^*) \bigl(f(T)-f(T^*)\bigr) = 2(\sqrt2-1)\bar\epsilon_B^2\lambda_d(T^*) \bigl(g(X)-g^*\bigr),
\end{align}
on the ball
\begin{align*}
\|\Delta\|_F \le r_{\rm{PL}} = 4(\sqrt2-1)\bar\epsilon_B\lambda_d(T^*).
\end{align*}
\end{proof}

\subsection{Proof of Theorem~\ref{thm:per-entry-rip}}\label{app:masked-mle}

\begin{proof}:
Let $b(u):=\log(1+e^u)$, so $b'=\sigma$ and $b''=\sigma'$, and write $L=\log(2n/\eta)$, $\epsilon_B=\sigma'(B)$. Let
\begin{align*}
\widehat\Theta:=\rho^*\mathbf1\mathbf1^\top+\widehat X\widehat X^\top,
\qquad
\Delta:=\widehat\Theta-\Theta^\star,
\qquad
\mathcal E:=M\circ(A-P^\star),
\end{align*}
where $\mathcal E$ is the matrix of Lemma~\ref{lem:Z-op}. Since $\tilde A=M\circ A$ and $M$ is binary, $M_{ij}\tilde A_{ij}=M_{ij}A_{ij}$, so
\begin{align*}
\ell(\Theta):=\sum_{i<j}M_{ij}\big[b(\Theta_{ij})-A_{ij}\Theta_{ij}\big],\qquad \ell(X,\rho^*)=\ell(\rho^*\mathbf1\mathbf1^\top+XX^\top).
\end{align*}

By optimality of $\widehat X$ over $\mathcal N_B\ni X^*$, we have $\ell(\widehat\Theta)\le\ell(\Theta^\star)$, and hence
\begin{align*}
\ell(\Theta^\star)-\ell(\widehat\Theta)\ge0.
\end{align*}

Using $b'=\sigma$ and expanding the difference,
\begin{align*}
\ell(\Theta^\star)-\ell(\widehat\Theta)
&=\sum_{i<j}M_{ij}\big(A_{ij}-P^\star_{ij}\big)\Delta_{ij}
-\sum_{i<j}M_{ij}\Big(b(\widehat\Theta_{ij})-b(\Theta^\star_{ij})-b'(\Theta^\star_{ij})\Delta_{ij}\Big)\\
&=\frac12\langle\mathcal E,\Delta\rangle_F-\sum_{i<j}M_{ij}\Big(b(\widehat\Theta_{ij})-b(\Theta^\star_{ij})-b'(\Theta^\star_{ij})\Delta_{ij}\Big),
\end{align*}
because $\mathcal E$ and $\Delta$ are symmetric and $\mathcal E$ has zero diagonal.

By Taylor's theorem, for each $i<j$ there is $\xi_{ij}$ between $\Theta^\star_{ij}$ and $\widehat\Theta_{ij}$ with
\begin{align*}
b(\widehat\Theta_{ij})-b(\Theta^\star_{ij})-b'(\Theta^\star_{ij})\Delta_{ij}=\frac12\,b''(\xi_{ij})\,\Delta_{ij}^2 .
\end{align*}
Both $\widehat\Theta_{ij}$ and $\Theta^\star_{ij}$ lie in $[-B,B]$, so $|\xi_{ij}|\le B$ and $b''(\xi_{ij})=\sigma'(\xi_{ij})\ge\epsilon_B$. It follows that
\begin{align*}
\sum_{i<j}M_{ij}\Big(b(\widehat\Theta_{ij})-b(\Theta^\star_{ij})-b'(\Theta^\star_{ij})\Delta_{ij}\Big)
\ge\frac{\epsilon_B}{2}\sum_{i<j}M_{ij}\Delta_{ij}^2
=\frac{\epsilon_B}{4}\|M\circ\Delta\|_F^2,
\end{align*}
where the last equality uses symmetry, $M\circ M=M$ and $M_{ii}=0$.

Combining with $\ell(\Theta^\star)-\ell(\widehat\Theta)\ge0$, we obtain
\begin{align}
\frac{\epsilon_B}{2}\,\|M\circ\Delta\|_F^2\ \le\ \langle\mathcal E,\Delta\rangle_F. \label{eq:mle-basic}
\end{align}

Since $\Delta=[\widehat X,X^*]\,\mathrm{diag}(I_d,-I_d)\,[\widehat X,X^*]^\top$, we have $\operatorname{rank}(\Delta)\le2d$. Moreover $\|\Delta\|_\infty\le2B$, because off-diagonal logits of both matrices lie in $[-B,B]$ and $\Delta_{ii}=\|\widehat x_i\|_2^2-\|x_i^*\|_2^2\in[-B,B]$.

By the matrix H\"older inequality and $\|\Delta\|_*\le\sqrt{2d}\,\|\Delta\|_F$,
\begin{align}
\langle\mathcal E,\Delta\rangle_F\le\|\mathcal E\|_{\mathrm{op}}\|\Delta\|_*\le\sqrt{2d}\,\|\mathcal E\|_{\mathrm{op}}\|\Delta\|_F. \label{eq:mle-nuc}
\end{align}

To control $\|\mathcal E\|_{\mathrm{op}}$ we apply Lemma~\ref{lem:Z-op}. With probability at least $1-\eta$, and for $n\alpha\gtrsim L$,
\begin{align}
\|\mathcal E\|_{\mathrm{op}}\le C_1\sqrt{n\alpha L}. \label{eq:mle-noise}
\end{align}
In this case, assume $M$ satisfies \eqref{eq:rs}. If $\|\Delta\|_F\ge\tau_0$, then \eqref{eq:rs} applies to $\Delta$ and gives $\|M\circ\Delta\|_F^2\ge\frac\alpha2\|\Delta\|_F^2$, hence by \eqref{eq:mle-basic}
\begin{align*}
\frac{\epsilon_B\alpha}{4}\|\Delta\|_F^2\le\langle\mathcal E,\Delta\rangle_F .
\end{align*}
Combining this with \eqref{eq:mle-nuc} gives
\begin{align*}
\|\Delta\|_F\le\frac{4\sqrt{2d}}{\epsilon_B\alpha}\|\mathcal E\|_{\mathrm{op}},
\qquad\text{and therefore}\qquad
\|\Delta\|_F^2\le\frac{32\,d}{\epsilon_B^2\alpha^2}\|\mathcal E\|_{\mathrm{op}}^2 .
\end{align*}
Substituting \eqref{eq:mle-noise},
\begin{align*}
\|\Delta\|_F^2\le C\,\frac{dnL}{\epsilon_B^2\,\alpha}.
\end{align*}
If instead $\|\Delta\|_F<\tau_0$, then $\|\Delta\|_F^2<\tau_0^2=C_2B^2\,dnL/\alpha$, and since $\epsilon_B=e^B/(1+e^B)^2\le e^{-B}$ gives $B^2\le\epsilon_B^{-2}$, the same bound holds with $C\ge C_2$.

Finally, since $\sigma$ is $\tfrac14$-Lipschitz,
\begin{align*}
\|\widehat P-P^\star\|_{F,\mathrm{off}}^2
=\|\sigma(\widehat\Theta)-\sigma(\Theta^\star)\|_{F,\mathrm{off}}^2
\le\frac1{16}\|\Delta\|_F^2
\le C\,\frac{dnL}{\epsilon_B^2\,\alpha}.
\end{align*}
Dividing by $n(n-1)\ge n^2/2$ leads to
\begin{align}
\frac{1}{n(n-1)}\|\widehat P-P^\star\|_{F,\mathrm{off}}^2\le\frac{C_0}{\epsilon_B^2}\,\frac{dL}{\alpha n}.
\end{align}
\end{proof}

\section{Proof of corollaries}

\subsection{Proof of Corollary~\ref{cor:case-fixed-floor}}\label{app:fixed}
\begin{proof}
Since $s_is_j \in \{-1,1\}$,
\begin{align*}
    P^* = \frac{p+q}{2}\mathbf 1\mathbf 1^\top + \frac{p-q}{2}ss^\top
\end{align*}
with every diagonal entry equal to $p$. Using $H\mathbf 1 = 0$, $Hs=s$, $A=P^*-D+\mathcal E$, and $D=p\,I$,
\begin{align*}
    \hat S = HAH = \frac{p-q}{2}ss^\top - pH + H\mathcal EH
\end{align*}

By Weyl's inequality, fixing $d=1$,
\begin{align*}
    \|\hat S - [\hat S]_{1,+}\|_{\mathrm{op}} \le \|H\mathcal EH - pH\|_{\mathrm{op}}
\end{align*}
and by the triangle inequality,
\begin{align*}
    \left\|[\hat S]_{1,+} - \frac{p-q}{2}ss^\top\right\|_{\mathrm{op}} \le 2\|H\mathcal EH-pH\|_{\mathrm{op}}
\end{align*}
The left-hand matrix has rank at most two, so its squared Frobenius norm is at most twice its squared operator norm; dividing by $\sigma'(\rho^*)n^2$ and using the definition of $c_t$,
\begin{align*}
    \frac{\mathbb E\|\hat T_0-T^*\|_F^2}{n^2} \le \frac{8\,\mathbb E\|H\mathcal EH-pH\|_{\mathrm{op}}^2}{n^2\sigma'(\rho^*)^2}
\end{align*}
Since $\mathbb E\|\mathcal E\|_{\mathrm{op}} = O(n\log n)$, $\|H\|_{\mathrm{op}}=1$, and $p$ is fixed, the right-hand side vanishes. Writing $T^*=tss^\top$ and $\|ss^\top\|_F=n$,
\begin{align*}
    \hat T_0 - T^* = (\hat T_0 - c_tss^\top) + (c_t-t)ss^\top
\end{align*}
and squaring and taking expectations leaves
\begin{align*}
    \frac{\|(c_t-t)ss^\top\|_F^2}{n^2} = (c_t-t)^2
\end{align*}
which proves the claim.
\end{proof}

\subsection{Proof of Corollary~\ref{cor:case-shrinking}}
\label{app:shrinking}

\begin{proof}
Under the stated assumptions, the Taylor and diagonal contributions satisfy
\begin{align*}
    \|C\|_F \le \frac{e^{\tau_n}}{6}\|(T^*)^{\circ 3}\|_F + \frac{\sqrt{2d}\,\|D\|_{\mathrm{op}}}{\sigma'(\rho^*)} = O(n\tau_n^3+1) = o(\sqrt n)
\end{align*}
and by Taylor's theorem $\|R\|_F = O(n\tau_n^2)$, so $\|H(R-D)H\|_{\mathrm{op}} = O(n\tau_n^2+1)$. The fourth-moment bound for centered Bernoulli noise together with Minkowski's inequality gives
\begin{align*}
    (\mathbb E\|Z\|_{\mathrm{op}})^{1/4} = O\big(n\tau_n^2+\sqrt{n\log n}+\log n+1\big)
\end{align*}
hence $(\mathbb E\|Z\|_{\mathrm{op}})^{1/4}=O(n^2\tau_n^4+n\log n+1)$. Combined with the spectral remainder bound and $\lambda_d(T^*)\ge cn\tau_n$,
\begin{align*}
    r = O\!\left(n\tau_n^3 + \frac{\log n}{\tau_n} + \frac{1}{n\tau_n}\right) = o(\sqrt n)
\end{align*}
so $\|C\|_F + r = o(\sqrt n)$. For the variance term, let $h_i=(P_0)_{ii}$. Expanding $\mathcal L(F^{kl})$,
\begin{align*}
    \|\mathcal L(F^{kl})\|_F^2 = 2\Big[\big(1-\tfrac1n\big)(h_k+h_l) - \tfrac{2(P_0)_{kl}}{n} - h_kh_l - (P_0)_{kl}^2\Big]
\end{align*}
Using $P_0\mathbf 1=0$, $P_0^2=P_0$, $\mathrm{tr}(P_0)=d$,
\begin{align*}
    \sum_{k<l}(h_k+h_l) = (n-1)d, \quad \sum_{k<l}(P_0)_{kl} = -\frac d2, \quad \sum_{k<l}h_kh_l = \frac{d^2-\sum_ih_i^2}{2}, \quad \sum_{k<l}(P_0)_{kl}^2 = \frac{d-\sum_ih_i^2}{2}
\end{align*}
so that
\begin{align*}
    \sum_{k<l}\|\mathcal L(F^{kl})\|_F^2 = 2dn - d^2 - 5d + \frac{4d}{n} + 2\sum_ih_i^2 = 2dn+O(1)
\end{align*}
since $d$ is fixed and $\sum_ih_i^2\le d$. As $\tau_n\to0$, $P^*_{kl}(1-P^*_{kl})=\sigma'(\rho^*+T^*_{kl})=\sigma'(\rho^*)\{1+o(1)\}$, giving total variance
\begin{align*}
    V_{\mathrm{tot}} = \frac{2dn}{\sigma'(\rho^*)}\{1+o(1)\}
\end{align*}
From the MSE bound in Theorem~\ref{thm:case-bias-variance},
\begin{align*}
    \Big|\mathbb E\|\hat T_0-T^*\|_F^2 - \big(\|B_2\|_F^2+V_{\mathrm{tot}}\big)\Big| \le 2\sqrt{\|B_2\|_F^2+V_{\mathrm{tot}}}\,(\|C\|_F+r) + (\|C\|_F+r)^2
\end{align*}
and the right-hand side is $o(\|B_2\|_F^2+n)$. Dividing by $n^2$ and substituting $V_{\mathrm{tot}}$ proves the claim.
\end{proof}

\subsection{Proof of Corollary~\ref{cor:init-via-bias-variance}}\label{app:init}
\begin{proof}
By Markov's inequality applied to $\|\hat T_0-T^*\|_F^2$,
\begin{align}
\Pr\big(\|\hat T_0-T^*\|_F>r_{\mathrm{PL}}\big)=\Pr\big(\|\hat T_0-T^*\|_F^2>r_{\mathrm{PL}}^2\big)\le\frac{\mathbb E\|\hat T_0-T^*\|_F^2}{r_{\mathrm{PL}}^2}\le\eta,
\end{align}
where the last step is \eqref{eq:entry-cond}. By Theorem~\ref{thm:case-bias-variance}, $\mathbb E\|\hat T_0-T^*\|_F^2$ is $n^2$ times the right-hand side of \eqref{eq:case-mse-exact}, so \eqref{eq:entry-cond} is a condition on the four terms there. Hence $\|\hat T_0-T^*\|_F\le r_{\mathrm{PL}}$ with probability at least $1-\eta$.

It remains to justify the existence of the embedding. Since $\hat T_0=\sigma'(\rho^*)^{-1}[HAH]_{d,+}$ is positive semidefinite of rank at most $d$, there is $\hat X_0\in\mathbb R^{n\times d}$ with $\hat X_0\hat X_0^\top=\hat T_0$ and $\hat X_0^\top\mathbf 1=0$. If in addition $\hat X_0\in\mathcal C_B$ and $\hat T_0\in\mathcal D_B^{\rho^*}$, then $\hat X_0$ lies in the region of Theorem~\ref{thm:local-pl-radius}, and the theorem applies.
\end{proof}

\begin{proof}[Proof of Corollary~\ref{cor:shrinking-entry}]
Let $\tau=\tau_n\to0$. For large $n$: $\|x_i^*\|_2^2=T^*_{ii}\le\tau\le1\le B$, so $X^*\in\mathcal C_B$; $|\rho^*+T^*_{ij}|\le|\rho^*|+\tau\le B$, so $T^*\in\mathcal D_B^{\rho^*}$; and $\lambda_d(T^*)\ge cn\tau_n\to\infty$ (since $\log n/(\sqrt n\tau_n)\to0$ gives $n\tau_n\to\infty$), so $\lambda_d(T^*)>2B/(\sqrt2-1)$ and $c_{\mathrm{off}}\ge\tfrac12$. Hence $\bar\epsilon_B\ge\tfrac14\epsilon_B$ and
\begin{align}
r_{\mathrm{PL}}=4(\sqrt2-1)\bar\epsilon_B\lambda_d(T^*)\ge c'\,n\tau_n,\qquad c':=(\sqrt2-1)\,c\,\epsilon_B .
\end{align}
Next we bound $\|B_2\|_F$. Since $|\sigma''(\rho^*)/(2\sigma'(\rho^*))|=|1-2\sigma(\rho^*)|/2\le\tfrac12$, and $\mathcal L(M)=\mathcal L(HMH)$ with $\|\mathcal L(M')\|_F^2=\|P_0M'P_0\|_F^2+2\|P_0^\perp M'P_0\|_F^2\le\|M'\|_F^2$ for symmetric $M'=HMH$, we get
\begin{align}
\|B_2\|_F\le\tfrac12\|(T^*)^{\circ2}\|_F\le\tfrac12\,\tau\,\|T^*\|_F\le\tfrac12\,n\tau^2 .
\end{align}
By Corollary~\ref{cor:case-shrinking}, for large $n$, $\mathbb E\|\hat T_0-T^*\|_F^2\le2\|B_2\|_F^2+Kn\le\tfrac12n^2\tau^4+Kn$ with $K:=2d/\sigma'(\rho^*)+1$. Therefore
\begin{align}
\frac{\mathbb E\|\hat T_0-T^*\|_F^2}{r_{\mathrm{PL}}^2}\le\frac{\tau^2}{2c'^2}+\frac{K}{c'^2}\cdot\frac{1}{n\tau^2}\longrightarrow0,
\end{align}
because $\tau_n\to0$ and $n\tau_n^2\ge(\log n)^2\to\infty$ by the rate condition $\log n/(\sqrt n\tau_n)\to0$. So \eqref{eq:entry-cond} holds for all large $n$, and Corollary~\ref{cor:init-via-bias-variance} gives the claim.
\end{proof}

\subsection{Proof of Corollary~\ref{cor:linear-conv}}\label{app:linear}
\begin{proof}
\emph{Smoothness.} Since $\nabla g(X)=\{(\mathbf 1\mathbf 1^\top-I)\circ(\sigma(XX^\top+\rho^*\mathbf 1\mathbf 1^\top)-P^*)\}X$, Lemma~\ref{lipschitz} with $M=\mathbf 1\mathbf 1^\top-I$, $N=P^*$ and $\rho=\rho^*$ shows that $\nabla g$ is $L_g$-Lipschitz on $\mathcal C_B$ with $L_g=n(B/2+1)$. Since $\mathcal C_B$ is convex, the segment $[X^{(t)},X^{(t+1)}]$ lies in $\mathcal C_B$ whenever both endpoints do, so for $s\le1/L_g$ the descent lemma gives
\begin{align}
g(X^{(t+1)})\le g(X^{(t)})-s\|\nabla g(X^{(t)})\|_F^2+\tfrac{L_gs^2}{2}\|\nabla g(X^{(t)})\|_F^2\le g(X^{(t)})-\tfrac s2\|\nabla g(X^{(t)})\|_F^2. \label{eq:L1}
\end{align}

\emph{Induction.} Write $\Delta_t:=X^{(t)}X^{(t)\top}-T^*$. We show that for all $t$, $\|\Delta_t\|_F\le r_{\mathrm{PL}}$ and $g(X^{(t)})-g^*\le(1-s\mu)^t\big(g(X^{(0)})-g^*\big)$. At $t=0$, $\|\Delta_0\|_F\le r_{\mathrm{GD}}\le r_{\mathrm{PL}}$ because $2\sqrt{\bar\epsilon_B}\le2\sqrt{1/8}<1$. Suppose both hold at $t$. Since $X^{(t)}\in\mathcal N_B$ and $\|\Delta_t\|_F\le r_{\mathrm{PL}}$, Theorem~\ref{thm:local-pl-radius}(ii) and \eqref{eq:L1} give
\begin{align}
g(X^{(t+1)})-g^*\le g(X^{(t)})-g^*-\tfrac s2\|\nabla g(X^{(t)})\|_F^2\le(1-s\mu)\big(g(X^{(t)})-g^*\big),
\end{align}
which is the first claim at $t+1$ (note $1-s\mu\ge0$). In particular $g(X^{(t+1)})\le g(X^{(0)})$. Since $X^{(t+1)}\in\mathcal N_B$, Lemma~\ref{lem:quad-growth} applies at $X^{(t+1)}$, and with its upper bound at $X^{(0)}$,
\begin{align}
\frac{\bar\epsilon_B}{2}\|\Delta_{t+1}\|_F^2\le g(X^{(t+1)})-g^*\le g(X^{(0)})-g^*\le\tfrac18\|\Delta_0\|_F^2,
\end{align}
so $\|\Delta_{t+1}\|_F\le\|\Delta_0\|_F/(2\sqrt{\bar\epsilon_B})\le r_{\mathrm{PL}}$, completing the induction. Finally, applying the same lower bound at $X^{(t)}$ together with the first claim,
\begin{align}
\frac{\bar\epsilon_B}{2}\|\Delta_t\|_F^2\le g(X^{(t)})-g^*\le(1-s\mu)^t\cdot\tfrac18\|\Delta_0\|_F^2,
\end{align}
which gives the second claim.
\end{proof}


\section{Implementation details}\label{app:implementation}

Here, we discuss the convergence behavior of Algorithm~\ref{alg:apgd} as implemented: exact projection onto $\mathcal C_B$, exact minimization of the intercept, and Armijo backtracking line search (\citet{armijo1966minimization}).

\begin{theorem}
\label{thm:global-stationarity}
Let $M$ be the realized mask and let $\{(X^{(t)},\rho^{(t)})\}_{t\ge0}$ be the iterates of Algorithm~\ref{alg:apgd} from any feasible initialization $X^{(0)}\in\mathcal C_B$, $\rho^{(0)}\in\mathbb R$, where the $X$-step is the Euclidean projection onto $\mathcal C_B$, the $\rho$-step is an exact minimizer $\rho^{(t+1)}\in\arg\min_{\rho\in\mathbb R}\ell(X^{(t+1)},\rho)$, assumed to exist at every iteration, and Armijo backtracking is continued until acceptance. Let $\ell_t:=\ell(X^{(t)},\rho^{(t)})$ and $D_t:=s_t^{-1}(X^{(t)}-X^{(t+1)})$. Then, with $L:=n(B/2+1)$, the accepted step sizes satisfy $s_t\ge s_{\min}:=\min\{s_0,\,2\gamma(1-\kappa)/L\}>0$, $\ell_t$ is non-increasing and converges to a finite limit, and
\begin{align}
\sum_{t=0}^{\infty}\|D_t\|_F^2\le\frac{\ell_0}{\kappa s_{\min}}<\infty,
\qquad
\|D_t\|_F\longrightarrow0,
\qquad
\min_{0\le t<N}\|D_t\|_F\le\sqrt{\frac{\ell_0}{\kappa s_{\min}N}} .
\end{align}
\end{theorem}

\begin{proof}
Fix $t$ and let $\nabla_t:=\nabla_X\ell(X^{(t)},\rho^{(t)})$. For a trial step $s>0$ let $Y:=\Pi_{\mathcal C_B}(X^{(t)}-s\nabla_t)$. Since $\mathcal C_B$ is closed and convex, the projection satisfies $\langle X^{(t)}-s\nabla_t-Y,\,Z-Y\rangle\le0$ for all $Z\in\mathcal C_B$. Taking $Z=X^{(t)}$,
\begin{align}
\|Y-X^{(t)}\|_F^2\le-s\,\langle\nabla_t,\,Y-X^{(t)}\rangle,
\qquad\text{so}\qquad
\langle\nabla_t,\,Y-X^{(t)}\rangle\le0. \label{eq:gs-proj}
\end{align}
By Lemma~\ref{lipschitz} (with $N=\tilde A$, valid for every $\rho\in\mathbb R$), $\nabla_X\ell(\cdot,\rho^{(t)})$ is $L$-Lipschitz on $\mathcal C_B$ with $L=n(B/2+1)$ independent of $\rho^{(t)}$, and the segment $[X^{(t)},Y]$ lies in $\mathcal C_B$, so the descent lemma and \eqref{eq:gs-proj} give
\begin{align}
\ell(Y,\rho^{(t)})
&\le\ell_t+\langle\nabla_t,Y-X^{(t)}\rangle+\tfrac L2\|Y-X^{(t)}\|_F^2\nonumber\\
&\le\ell_t+\Big(1-\tfrac{Ls}{2}\Big)\langle\nabla_t,Y-X^{(t)}\rangle. \label{eq:gs-descent}
\end{align}
The Armijo test is $\ell(Y,\rho^{(t)})\le\ell_t+\kappa\langle\nabla_t,Y-X^{(t)}\rangle$. Since $\langle\nabla_t,Y-X^{(t)}\rangle\le0$, \eqref{eq:gs-descent} implies it whenever $1-\frac{Ls}{2}\ge\kappa$, that is,
\begin{align}
s\le\frac{2(1-\kappa)}{L}\ \Longrightarrow\ \text{accepted}.
\end{align}
Backtracking multiplies $s$ by $\gamma$ starting from $s_0$. So the loop terminates, and either $s_t=s_0$ or the previous trial $s_t/\gamma$ was rejected, hence
\begin{align}
s_t\ge\min\Big\{s_0,\ \frac{2\gamma(1-\kappa)}{L}\Big\}=s_{\min}>0 .
\end{align}

At the accepted step $X^{(t+1)}=Y$, so $\|X^{(t+1)}-X^{(t)}\|_F=s_t\|D_t\|_F$. With \eqref{eq:gs-proj} and the Armijo test,
\begin{align}
\ell(X^{(t+1)},\rho^{(t)})
&\le\ell_t+\kappa\langle\nabla_t,X^{(t+1)}-X^{(t)}\rangle\nonumber\\
&\le\ell_t-\frac{\kappa}{s_t}\|X^{(t+1)}-X^{(t)}\|_F^2\nonumber\\
&=\ell_t-\kappa s_t\|D_t\|_F^2\ \le\ \ell_t-\kappa s_{\min}\|D_t\|_F^2 .
\end{align}
Exact minimization over $\rho$ gives $\ell_{t+1}\le\ell(X^{(t+1)},\rho^{(t)})$, hence
\begin{align}
\ell_{t+1}\le\ell_t-\kappa s_{\min}\|D_t\|_F^2. \label{eq:gs-decrease}
\end{align}
Each term of $\ell$ is $M_{ij}\{\log(1+e^{\Theta_{ij}})-\tilde A_{ij}\Theta_{ij}\}\ge0$, so $\ell_t\ge0$. Being non-increasing and bounded below, $\ell_t$ converges to a finite limit. Summing \eqref{eq:gs-decrease} over $t<N$,
\begin{align}
\kappa s_{\min}\sum_{t<N}\|D_t\|_F^2\le\ell_0-\ell_N\le\ell_0 ,
\end{align}
which gives $\sum_t\|D_t\|_F^2\le\ell_0/(\kappa s_{\min})<\infty$ and therefore $\|D_t\|_F\to0$. Finally
\begin{align}
N\min_{t<N}\|D_t\|_F^2\le\sum_{t<N}\|D_t\|_F^2\le\frac{\ell_0}{\kappa s_{\min}}
\ \Longrightarrow\ 
\min_{t<N}\|D_t\|_F\le\sqrt{\frac{\ell_0}{\kappa s_{\min}N}}=O(N^{-1/2}).
\end{align}
\end{proof}

\begin{remark}
$\mathcal C_B$ is the intersection of the subspace $\{X:\ \mathbf1^\top X=0\}$, with projection $X\mapsto HX$, and the product of $\{X:\ \|x_i\|_2^2\le B\}$, with projection of $x_i\mapsto x_i\min\{1,\sqrt B/\|x_i\|_2\}$. Since, both are convex and closed form, so $\Pi_{\mathcal C_B}$ is computed by Dykstra's alternating projection algorithm \citep{dykstra1983algorithm,boyle1986method}, which converges to the Euclidean projection onto the intersection, which was previously implemented in \citep{universal_latent, chen2026noisy}.
\end{remark}

\subsection{Additional simulation results}\label{app:rho_cost}

\begin{figure}[t]
\centering
\begin{subfigure}[t]{0.8\textwidth}
  \centering
  \includegraphics[width=\linewidth]{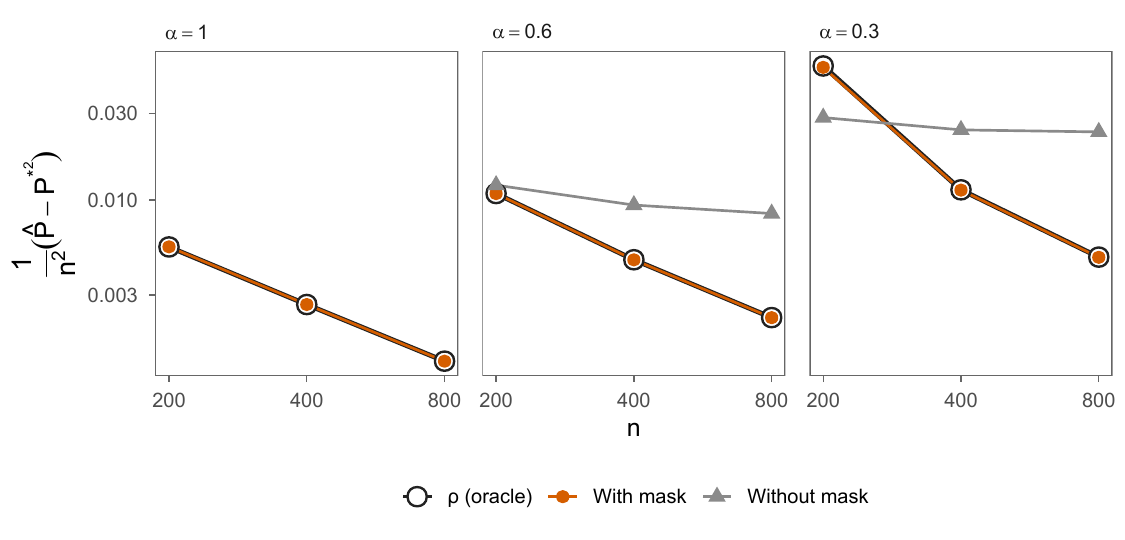}
  \caption{Mean squared error of $\hat P$}
\end{subfigure}

\vspace{0.5ex}

\begin{subfigure}[t]{0.8\textwidth}
  \centering
  \includegraphics[width=\linewidth]{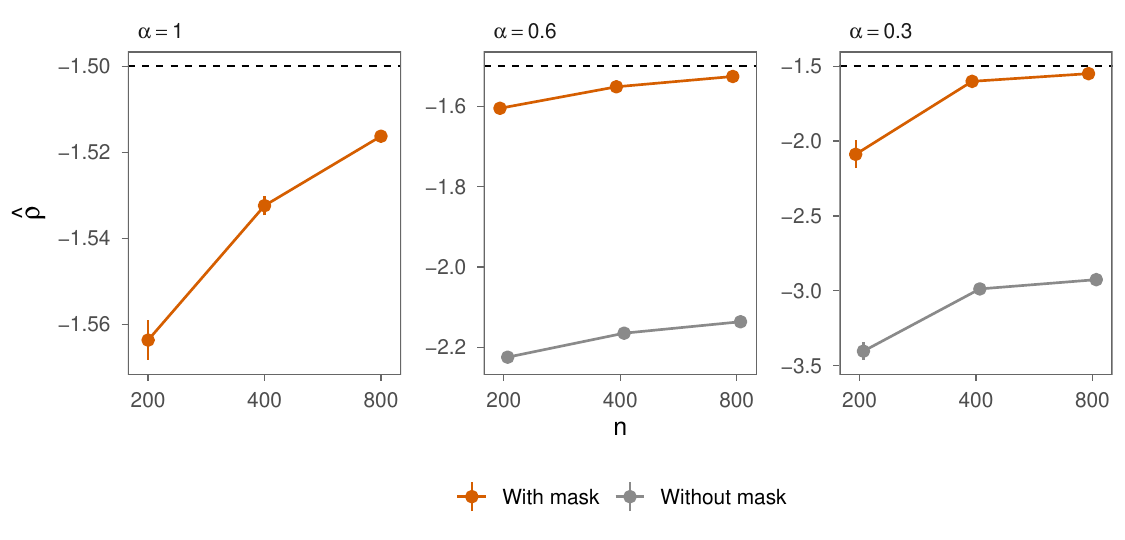}
  \caption{$\hat\rho$ (dashed line: $\rho^*$; bars: $\pm2$ SE)}
\end{subfigure}
\caption{Oracle, with-mask and without-mask joint estimation across $n$ and $\alpha$.}
\label{fig:rho_cost}
\end{figure}

We fit the MLE from the same cASE initialisation with the mask and $\rho$ known (oracle), with the mask and $\rho$ estimated jointly, and without the mask (unobserved pairs treated as non-edges), with $K=3$ blocks, $d=2$, $\rho^*=-1.5$, $n\in\{200,400,800\}$, $\alpha\in\{1,0.6,0.3\}$ and $100$ replications. As Figure~\ref{fig:rho_cost} shows, jointly estimating $\rho$ matches the oracle. Without the mask the error plateaus, since the fit targets $\alpha P^\star$, and $\hat\rho$ is biased by about $-0.6$ and $-1.4$ at $\alpha=0.6$ and $0.3$. At $\alpha=1$ the with-mask and without-mask fits coincide.

\subsection{Real data experiments}

\paragraph{Common settings.}
The embedding dimension of the ASE and the cASE is the Zhu--Ghodsi elbow of the corresponding spectrum \citep{zhu2006automatic}. The gradient-based estimator is initialised at the ASE, and the MLE at the cASE with the cASE dimension. The ASE and the cASE are computed from $A\circ M$, with unobserved entries set to zero. The bound is $B=2\max_i\|\hat x_i^{\mathrm{cASE}}\|_2^2$. The intercept is initialised at the logit of the observed edge density and re-estimated at every iteration by root finding. The projection onto $\mathcal C_B$ uses Dykstra's algorithm with tolerance $10^{-8}$ max-iterations $500$. The line search uses $s_0=0.1$, $\gamma=0.3$ and $\kappa=0.01$ or can be selected by grid search. The iteration stops when the log-likelihood, $X$ and $\rho$ is constant for ten consecutive iterations (tolerances $10^{-5}$, $10^{-5}$, $10^{-6}$) or at the iteration cap. Gaussian mixtures are fitted with \texttt{mclust} and the number of components is chosen by BIC. \footnote{Code is available upon request.}

We compute $\zeta=|u_1^\top\mathbf 1|/\sqrt n$ from the leading eigenvector $u_1$ of the true adjacency matrix. We obtain $\zeta=0.69$ for London transport, $\zeta=0.91$ for Caltech and $\zeta=0.96$ for Rice.

\paragraph{Facebook100.}
We build $A$ and $M$ from the dormitory and graduation year, remove the nodes with fewer than two observed dyads, and fit all five estimators. The MLE runs for at most $10{,}000$ iterations at Caltech and $5{,}000$ at Rice. missSBM is fitted with double-standard sampling, with the number of blocks chosen by ICL over $1,\dots,50$ (Caltech) or $1,\dots,80$ (Rice). The AUC uses the pairs with $M_{ij}=1$, and the ARI uses the type-A nodes in communities with at least three members. For Table~\ref{tab:missing}, the pairs with $M_{ij}=0$ are grouped by the unordered pair of (dormitory, year) profiles and the fitted values are averaged within each group.

\paragraph{London Underground.}
The baseline network $A^0$ connects two stations that share a line. For each disruption event, the masked pairs are the pairs of stations on the disrupted line that are connected before the removal of its affected edges and disconnected after it. A pair is labelled $1$ if the stations still share another line and $0$ otherwise. The union over events gives $10{,}523$ distinct pairs ($488$ with label $1$, $10{,}035$ with label $0$). The mask is zero on this union and the observed matrix is $M\circ A^{\mathrm{true}}$. The MLE step-size parameters are chosen from a grid by the log-likelihood of the observed entries, and missSBM uses dyad sampling with $7$ to $15$ blocks. The AUC, the precision--recall AUC and the mean squared error are computed on the masked pairs.

\end{document}